\documentclass[11pt]{article}
\usepackage[a4paper,margin=25mm]{geometry}
\usepackage{amsmath,amssymb,bm,booktabs,graphicx,xcolor,array,multirow}
\usepackage[round,authoryear]{natbib}
\providecommand{\Rey}{\mbox{\textit{Re}}}
\newcommand{\utau}{u_\tau}
\newcommand{\lp}{\ell^+}

\newcommand{\Ret}{\Rey_\tau}
\newcommand{\Reth}{\Rey_\theta}
\newcommand{\lameff}{\lambda_{\mathrm{eff}}}

\newcommand{\Pone}[1]{P1, \@ifundefined{pone@#1}{\textcolor{red}{\textbf{[P1:#1]}}}{\csname pone@#1\endcsname}}
\newcommand{\ponedef}[2]{\expandafter\def\csname pone@#1\endcsname{#2}}
\usepackage{url}
\usepackage[hidelinks]{hyperref}

\title{The celerity of wall footprints: stress and pressure as multiscale signatures of wall turbulence}
\author{M. Miozzi\\[4pt]
\small INM-CNR, Institute of Marine Engineering, National Research Council,\\
\small Via di Vallerano 139, 00128 Rome, Italy\\
\small\texttt{massimo.miozzi@cnr.it}\\
\small ORCID: \href{https://orcid.org/0000-0002-0031-9594}{0000-0002-0031-9594}}
\date{}

\begin{document}
\maketitle

\begin{abstract}

The celerity of a wall footprint left by a scalar quantity on a no--slip, flow-bounding surface, such as that recorded by temperature- and pressure-sensitive paints, cannot be generated by local advection and reflects motions farther from the surface.
Whether celerity is a flow property or a pattern descriptor is examined by tracking wall stress and pressure with two trackers in direct numerical simulations of a turbulent channel ($Re_\tau=1000$) and a developing boundary layer, across a hierarchy of scales. Over the resolved scales the stress pattern displaces at about ten friction velocities, the mean velocity at $y^+ \approx 13$--$15$. In contrast, the pressure celerity grows with the scale, from $12$ to $17$ friction velocities, and on the three coarsest bands it equals the mean velocity at about $0.6\,\lameff/2\pi$. A kernel model, in which sources of uniform strength add coherently and move near the wall at the measured celerity of the stress, reproduces these bands. Their logarithmic growth follows the overlap law of Panton \& Linebarger, with a constant $\kappa_p \approx 0.43$ set by the near-wall profile. Read as a Clauser fit, with the wavelength in place of the wall distance, the slope gives the friction velocity without the pressure amplitude, within four per cent in two turbulent channels. Along the boundary layer, the fine bands of the stress, calibrated by one point sensor, follow the decrease of the friction velocity within $0.6$ per cent. These tests make the celerity an observable of the flow, and a measure of the friction velocity.
\end{abstract}

\noindent\textbf{Keywords:} turbulent boundary layers, turbulence measurement, boundary layer structure

\section{Introduction}\label{sec:intro}
The wall footprint of a turbulent flow, the pattern that the time-resolved pressure or temperature records on the bounding surface, carries information on the scale-dependent organization of wall-bounded turbulence, and is available where the flow field can hardly be measured. Its pattern superposes the traces of the wall-attached structures above it, of different size and living at different heights. Measured scale by scale, its celerity indicates which motions set the speed of each scale, and the height at which the mean flow moves at that speed.

A wall footprint is not a material quantity: its pattern moves with the motions that generate it, at whatever distance from the wall they lie. A time series at the wall becomes a spatial one only through a convection velocity. This is admissible if that velocity is known scale by scale, not as one value \citep{delalamo2004}, and only while the pattern persists \citep{dennis2008limitations}. Which near-wall motions generate skin friction has recently been addressed by attribution over networks trained to predict the wall shear \citep{cremades2026nearwall}; a celerity resolved by scale labels the carrier of each contribution.

The convection velocity is usually reported either as a single global value, averaged over the field of view, which hides any dependence on the size of the structures, or as a spectral ridge, one value per wavenumber, which resolves the scale but is still an average over the field and over time. To the author's knowledge, the celerity of wall footprints has not been presented as a field in space, time and scale, which is needed to relate it locally to the stress and to the pressure. The most complete scale-resolved account is that of \citet{renard2015}. In a boundary layer at $\Reth = 13\,000$, they derive a convection velocity for each frequency from a long time signal of the streamwise velocity and of its streamwise derivative, and show that the classical correlation-based velocity is a harmonic average of these values, weighted toward the finest scales. Their result is one velocity per frequency at each height, not a field. Infrared thermography in a turbulent boundary layer shows the smaller features of the wall heat transfer convecting at about ten friction velocities and the larger ones close to the free stream \citep{foroozan2025instantaneous}; the trackers used here resolve that dependence band by band and feature by feature.

Flow estimation from wall quantities mostly uses their amplitude. Linear and spectral stochastic estimation \citep{baars2016}, transfer functions \citep{sasaki2019transfer} and convolutional networks \citep{guastoni2021convolutional} predict the velocity above from the stress and the pressure at the wall, with models built on simulations. The buffer layer is reconstructed well, while farther out only the larger wall-attached eddies are observable \citep{encinar2019logarithmic}.

Temperature- and pressure-sensitive paints (TSP and PSP, see \citealp{liu2021a}) and similar surface techniques record these footprints in time, over the whole painted surface. Recent TSP applications give accurate, time-resolved temperature also under water, where infrared thermography and PSP do not work. In both paints the amplitude depends on the calibration and the illumination, and for PSP on the temperature of the model; for a thermal footprint it depends also on the thermal condition of the wall, the conduction in the substrate and the Prandtl number \citep{tiselj2001,mosyak2001,kong2000direct}. The displacement of the pattern does not use the amplitude. Only the thermal condition of the wall affects it: a thermal tracer in a liquid adds diffusion, conduction and a lag behind the shear, but follows the stress, and its celerity is that of the stress footprint lowered by a Prandtl-number factor \citep{hetsroni2004}, as \citet{miozzi2026part2} measures, within a few per cent due to the coating. Experiment and simulation can therefore be compared on wall observables: the wall pressure measured by PSP is a field of the DNS, and the stress pattern of the DNS is the counterpart of the thermal footprint measured by TSP (\S\ref{sec:limits}).

A first use is practical. If the celerity is proportional to the friction velocity \citep{eckelmann1974,kim1993}, the wall stress can be obtained from the motion of the pattern, without a thermal calibration. This approach has been used in water, from a foil in crossflow to a backward-facing ramp \citep{miozzi2020,miozzi2024,costantini2026ramp}, and in air in transonic flow \citep{costantini2021}. In these works the celerity was not tracked: it was the frame speed that best satisfies a frozen-pattern equation for the temperature fluctuations, a weak form of Taylor's hypothesis averaged in time (\emph{WTH} in what follows) \citep{delalamo2009,miozzi2019}. They had to assume three things: a constant tying the celerity to the friction velocity, its independence of scale, and Taylor's hypothesis itself (in a weak sense). On the band-passed footprints the weak form returns a time-averaged field of the celerity for each band \citep[see][for a broadband application]{miozzi2019}; tracking applies the same equations to each feature and at each time \citep{miozzi2026part3}.

Tracking measures the celerity directly, as the displacement of a pattern
between two frames, using the two formulations proposed in YATTS \citep{miozzi2026part3}. One imposes that the brightness of a local pattern does not change between two frames as in its ancestor YATS \citep{miozzi2004particle,stanislas2008}, the other complements the original formulation with a phase-constancy approach, sharing no component of its objective function with the original one \citep{miozzi2026part3}.
This paper uses YATTS as a dense tracker of wall patterns, resolved on a hierarchy of scales.

Tracking is proposed here as a tool for wall turbulence for four reasons: i) it returns a celerity for each feature, instant and band, a field in space, time and scale (\S\ref{sec:bands}); ii) the speed of each feature can be turned into a height through the mean profile, and related to the flow above through the Poisson kernel (\S\ref{sec:carrier}); iii) the coefficient of a footprint can be tested on a patch of the wall as well as on the whole dataset (\S\ref{sec:localread}); and iv) one instrument, with the same seeds and windows, measures both footprints, so that the influence of the instrument on their differences is minimized.

We write $x$, $y$ and $z$ for the streamwise, wall-normal and spanwise directions and $(u, v, w)$ for the velocity. A quantity is the sum of its mean and its fluctuation, $u = U + u'$, $p = P + p'$; on the turbulent channel the mean of $v$ and $w$ is zero, so that $v' = v$ and $w' = w$. $\rho$ is the density, $\nu$ the kinematic viscosity, $\tau_w$ the wall stress, $\utau = \sqrt{\langle\tau_w\rangle/\rho}$ the friction velocity and $\lp = \nu/\utau$ the viscous length; the superscript $+$ marks wall units.

Both routes, the WTH and tracking, use the celerity
through a sensor relation, written since \citet{eckelmann1974} with one
constant,
\begin{equation}
	\utau = U_c / C_c ,
	\label{eq:closure}
\end{equation}
with $U_c$ the celerity of a footprint, $U_u$ of the stress and $U_p$ of the pressure, and $C_c$ a
calibration coefficient. The convection velocity of the near-wall velocity fluctuations depends only weakly on scale \citep{kim1993}. Near the wall, the longer modes travel faster than the local mean \citep{delalamo2009,hutchins2011three}. The literature gives $C_u \approx 10$ \citep{kim1993}, but this value is usually assumed rather than measured, and its use is still debated: \citet{mathis2009} test their results against both a local and a global
one. This weak dependence on scale belongs to footprints whose wall value is set locally, as
the stress is; the wall pressure, which gathers its sources from a height of the order of its
wavelength, convects faster as its scale grows
\citep{kim1989,anantharamu2020,massey2026poisson,massey2026spectrum,deshpande2025pressure}.

\S\S\ref{sec:coefficient} and \ref{sec:localread} test this coefficient by letting it vary with the scale of the pattern, $C_c \equiv C_c(\lambda)$, and in space, $C_c \equiv C_c(x,z;\lambda)$. Since $C_c = U_c/\utau$ is the celerity in wall units, \eqref{eq:closure} is read in two ways: globally, whether $C_c$ depends on the scale of the pattern; locally, whether a value calibrated on the mean holds on a patch of the wall. Whether it holds at each instant, as a quasi-steady response would \citep{zhang2016qsqh}, is discussed in \S\ref{sec:offset}.

The present study addresses two points: what the mean celerity of a band indicates about the flow above, and at which height; and what a wall measurement can obtain from it, in particular the friction velocity, over the whole wall and on a patch of it, without the amplitude of the footprint. The two points share one question: whether the celerity of a band is a property of the flow, constrained by its equations and mean profile, or only a convenient description of the footprint. A law of the flow carried by the celerity would answer both.

The answers are retrieved on the turbulent channel at $\Ret = 1000$ of the Johns Hopkins Turbulence Database \citep[JHTDB,][]{li2008}, where fourteen wall-parallel planes allow the comparison with the flow above, and on a developing boundary layer \citep{zaki2013} at $\Ret \approx 320$--$490$, which tests the proposed approach where the flow evolves. A second turbulent channel from another code \citep{lozano2014time}, which played no part in building the model, is an independent test of the model and of the slope estimator of $\utau$ (\S\ref{sec:data}). The paper sets out and validates a method for measuring the celerity of each band by tracking a wall footprint, and the friction velocity from it, at one Reynolds number, and how its outcomes scale with $\Ret$ has to be considered as a prediction (\S\ref{sec:limits}).

We define celerity as the propagation speed of footprint fluctuation patterns, evaluated separately for each scale band as the median over its features, each with one vote. $U_p$ is thus not the propagation speed of a pressure wave. It differs from the classical convection velocity of the wall pressure, a spectral or correlation estimate that gives more weight to the energetic patterns; like any convection velocity, it depends on this weighting, and \S\ref{sec:kernel} shows by how much.

\S\ref{sec:data} describes the data, the trackers and the bands. \S\ref{sec:carrier} relates each footprint to the motions that set its speed: the near-wall cycle for the stress, the Poisson kernel for the pressure. \S\ref{sec:utau} shows that the celerity of the pressure carries the logarithmic law of the mean flow, and uses it to obtain the friction velocity, over the whole wall and along a developing boundary layer, with the limits of each estimate. \S\ref{sec:discussion} discusses in what sense the celerity is an observable of the flow, the heights that the wall gives access to, flows with pressure gradients and separation, and the fluctuation of the celerity. \S\ref{sec:conclusions} concludes.
\section{Data, trackers and bands}\label{sec:data}
\subsection{Data}\label{sec:fields}
The trackers are applied to three time-resolved direct numerical simulations: a turbulent channel at $\Ret\approx 1000$ \citep{graham2016web} and a transitional boundary layer \citep{zaki2013}, both from the JHTDB, and a second turbulent channel from another database \citep{lozano2014time}, which played no part in building the model (\S\ref{sec:secondch}). The celerity of the wall pressure and of the wall stress is extracted on the same flow, at the same points and instants, with the same trackers. The mean profile of the turbulent channel at $\Ret = 5200$ \citep{lee2015direct}, from the JHTDB, is used only to extend the kernel model (\S\ref{sec:kernel}) to a higher Reynolds number (\S\S\ref{sec:levelslope}, \ref{sec:reach}).
\subsubsection{The channel flow}\label{sec:channel}
The turbulent channel of the database \citep{graham2016web} is a direct
numerical simulation at $\Ret = 999.35$ ($1000$ in the following), driven by a constant mean pressure
gradient $dP/dx=0.0025$. It is periodic along the flow and across it over $8\pi\delta \times 3\pi\delta$, with $\delta$ the half-height, on a grid of $2048 \times 512 \times 1536$ points, $12.3\,\lp$ along the flow, $6.1\,\lp$
across it and from $0.017\,\lp$ at the wall to $6.2\,\lp$ at the centreline;
its fields are stored every $0.32\,t^+$, over about one flow-through time.

The wall footprint of the streamwise velocity $u$ comes from $y^+ = 0.2193$, where its mean profile is linear, so the streamwise velocity is proportional to the wall stress,
\begin{equation}
	\tau_w/\rho \;=\; \nu\,\partial u/\partial y \;\simeq\; \nu\,u/y ,
	\label{eq:tau}
\end{equation}
so the tracked pattern is that of the stress, and both sides of \eqref{eq:closure} are measured on the same field at the same instant. The approximation in \eqref{eq:tau} keeps the first term of the Taylor expansion of $u$ in $y$ about the wall. The second term adds to the stress: since at the wall $\nu\,\partial^2 u/\partial y^2 = \rho^{-1}\partial p/\partial x$, the tracked field is $u^+/y^+ = \tau_w^+ + (y^+/2)\,\partial p^+/\partial x^+ + O(y^{+2})$. Band by band this second term is $2.9$ per cent of the stress on the finest band and $0.6$ on the fifth, and nearly uncorrelated with it, so that it carries less than a thousandth of the energy of the band and cannot move its celerity appreciably.  

The pressure wall footprint comes from the same level at $y^+ = 0.2193$. There it differs from the wall pressure by $y\,\partial p/\partial y|_w = -y\,(\partial\tau_x/\partial x + \partial\tau_z/\partial z)$: $0.5$ per cent of the rms of the finest band, $0.2$ of the second and less than $0.1$ on the others. The pressure is defined up to a constant at each instant, so the mean of each frame is removed.

The velocity and pressure snapshots are brought from the moving grid of the stored data back to the wall frame by a Fourier translation. The spanwise direction is decimated by two to give a square pixel of $12.26\,\lp$, and frames are taken every fourth snapshot, $\delta t^+ = 1.30$, for a displacement of about one pixel. The base analysis of stress and pressure uses a block of $500$ consecutive snapshots. The trackers run on $125$ frames (one every four snapshots), $124$ pairs and $4.8\times10^6$ tracked features,
about $3.9\times10^4$ per pair, each carrying a celerity on every band, and the fourteen planes are taken at the same instants; the $k_x$~--~$\omega$ spectrum uses all $500$ snapshots. A longer dataset of both footprints, $1000$ frames at the same interval over about $1300\,t^+$, was tracked with the same settings; cut into eight consecutive blocks of $125$ frames, the first being the dataset above, it gives the spread of the estimates between blocks. Each block lasts $162\,t^+$, about $3.3\,\delta/U_b$, with $U_b$ the bulk velocity. Consecutive blocks share the largest structures, so this spread is a lower bound of the error.

Fourteen further planes, from $y^+ = 9.6$ to $996$, hold the streamwise and wall-normal velocity at the instants of the tracking, with a pixel of $24.5$ by $12.3\,\lp$. 

A wall-normal plane along the flow, at one spanwise position, holds the velocity on the $128$ lowest nodes of the grid, up to $y^+ = 288$, over the whole length of the channel with a pixel of
$12.3\,\lp$, for $3000$ consecutive snapshots $\delta t^+ = 0.32$ apart. Averaged along the flow and in time, it gives the mean velocity that turns a celerity into a height, and the profiles of the near-wall cycle: the Reynolds shear stress, the production and the r.m.s.\ streamwise fluctuation (\S\ref{sec:coefficient}, figure~\ref{fig:cycle}). The phase speed of its velocity fluctuations between consecutive snapshots gives the convection velocity at each height and wavelength; it tests the speed assumed for the sources of the pressure (\S\ref{sec:kernel}), and the fourteen planes extend it above $y^+ = 288$.

The mean profile used by the kernel model comes instead from the statistics of the database.

\subsubsection{The transitional boundary layer flow}\label{sec:transitional}
The transitional boundary layer of the same database \citep{zaki2013} is a
direct numerical simulation of a flat-plate boundary layer at zero pressure
gradient, laminar at the inflow,  at $U_\infty L/\nu = 800$ with $L$ the half-thickness of the
plate, that undergoes bypass transition under
free-stream disturbances and becomes turbulent downstream. 

The plate is resolved by $4097 \times 257 \times 2049$ points over
$1050L \times 40L \times 240L$, with a uniform streamwise spacing of
$0.29L$ over the stored region, $10.1\,\lp$ at $x = 1000L$, and $0.12$ and
$4.1\,\lp$ at the wall and across the flow.

Here, the flow is considered downstream of transition, over $x = 600$--$1000L$, where $\Ret = \utau\delta_{99}/\nu$, with $\delta_{99}$ the thickness of the layer, grows from about $320$ to $490$ and the coarse bands of the pressure reach the edge of the layer. Two windows are analysed, $x = 600$--$800L$ and $800$--$1000L$, at mean $\Ret = 367$ and $446$. There the layer is turbulent and close to the canonical one: the shape factor falls from $1.55$ to $1.50$ along the window, the mean profile follows the logarithmic law within a few tenths of a friction velocity, and the streamwise fluctuation peaks at $y^+ \approx 14$. The wall fields are taken every third stored snapshot, $\Delta t = 0.75\,L/U_\infty$ or $\delta t^+ \approx 1.2$, for $400$ frames over about $490\,t^+$; the trackers run on the $399$ consecutive pairs, and the errors come from eight consecutive blocks of about $60\,t^+$. Three settings differ from the turbulent channel. Each field is normalised by its profile along $x$, and each celerity by the local friction velocity. The bands are padded by replication, since the window is not periodic. 

\subsubsection{A second turbulent channel}\label{sec:secondch}
The second turbulent channel is the time-resolved channel of \citet{lozano2014time}, at $\Ret \approx 930$, computed with another code in a box of $2\pi\delta \times \pi\delta$. Its database stores the wall-normal vorticity and the Laplacian of the wall-normal velocity, not the velocity and the pressure: the velocity is rebuilt from them, and the wall pressure is computed by a Poisson solver. At the wall the second derivative of the wall-normal velocity, which enters the stress and the boundary condition of the pressure, is taken equal to the stored Laplacian, as no-slip requires. The errors of this reconstruction and of the Poisson solver, and the smaller box, are therefore part of the uncertainty of the tests on this channel (\S\S\ref{sec:kernel} and \ref{sec:reach}).
 Six blocks of $125$ frames each, the frames about $1.3\,t^+$ apart, are analysed on both walls, with a square pixel of $7.6\,\lp$.

\subsection{Trackers, bands and celerities}\label{sec:bands}\label{sec:class}
The trackers are those described in \citet{miozzi2026part3}, with the same bands and parameters for both footprints. The filters are isotropic log-Gabor filters: band $s$ is obtained with the transfer function
\begin{equation}
  G_s(|k|) = \exp\!\left[-\frac{\ln^2(|k|/k_s)}{2\ln^2 0.65}\right], \qquad k_s = \frac{2\pi}{\lambda_0},
  \label{eq:loggabor}
\end{equation}
centred on the nominal wavelengths $\lambda_0 = 4$, $8$, $16$, $32$, $64$ and $128$~px. The pressure has more energy than the stress at the largest scales, so the sixth band, at $128$~px, is added to reach the logarithmic layer. Each band is labelled by one number, its effective wavelength $\lameff$: the radial wavelength $\lambda = 2\pi/|k|$ at the mean of $|k|$ on the band, weighted by $|G_s|^2E$, with $E(k_x,k_z)$ the two-dimensional energy spectrum of the footprint (table~\ref{tab:bands}). 

The radial wavenumber is the variable of the kernel and reflects the isotropic character of the pressure, and we use it for both footprints; only the kernel of the pressure requires it. The median celerity of a band does not depend on the wavelength used to label it, and figure~\ref{fig:cmap}(b) places the stress at its streamwise wavelength. $\lameff^+$ runs from $56$ to $705$ on the stress and from $59$ to $1358$ on the pressure. Fourier modes along the flow are written $\lambda_x$. The notation is collected in table~\ref{tab:notation}.
\begin{table}
	{\footnotesize\setlength{\tabcolsep}{4pt}
		\begin{center}
			\begin{tabular}{lccccccc}
				\hline
				& \multicolumn{2}{c}{nominal} & \multicolumn{2}{c}{stress} & pressure & \multicolumn{2}{c}{window radius $R$} \\
				band & $\lambda_0$ [px] & $\lambda_0^+$ & $\lambda_{x,\mathrm{eff}}^+$ & $\lameff^+$ & $\lameff^+$ & [px] & [$\lp$] \\
				\hline
				b1 & 4   & 49   & 81  & 56  & 59   & 6  & 74   \\
				b2 & 8   & 98   & 129 & 97  & 102  & 8  & 98   \\
				b3 & 16  & 196  & 214 & 173 & 183  & 11 & 135  \\
				b4 & 32  & 392  & 389 & 341 & 354  & 21 & 257  \\
				b5 & 64  & 785  & 760 & 705 & 707  & 42 & 515  \\
				b6 & 128 & 1570 & --  & --  & 1358 & 84 & 1030 \\
				\hline
			\end{tabular}
	\end{center}}
	\caption{The bands on the turbulent channel, pixel $12.26\,\lp$. Isotropic
		log-Gabor filters of bandwidth $\sigma/f_0 = 0.65$, centred on the nominal
		wavelength $\lambda_0$; $\lameff$ is $2\pi$ over the mean $|k|$ of the band, with weight $|G_s|^2E$; it differs between the two footprints on the same filter because their spectra $E$ differ within the band.
		$\lambda_{x,\mathrm{eff}}$ is $2\pi$ over the mean $|k_x|$, with the weight $k_x^2|G_s|^2E$ of the tracker celerity, the weight of any gradient-based convection velocity \citep{delalamo2009,renard2015}; it serves only to place
		the trackers on the spectrum of figure~\ref{fig:cmap}(b). The sixth band is used for the pressure; on the stress, b6 and b7 appear only in figure~\ref{fig:cmap}(b), at $\lambda_{x,\mathrm{eff}}^+ = 1590$ and $3150$. $R$ is the window
		radius of the intensity tracker; the phase tracker uses $3$ and $6$~px on b1
		and b2 and the same radii above. On the transitional boundary layer the bands
		and windows are the same in pixels, with a pixel of $10.5 \times 12.6\,\lp$
		at $x = 800L$.}
	\label{tab:bands}
\end{table}

\begin{table}
\centering
\footnotesize
\setlength{\tabcolsep}{4pt}
\begin{tabular}{lll}
\toprule
symbol & meaning & defined in \\
\midrule
$U_c$, $C_c$ & celerity of a footprint, and in wall units, $U_c/\utau$ & \eqref{eq:closure} \\
$U_u$, $U_p$ & celerity of the stress and of the pressure footprint & \eqref{eq:closure} \\
$C_u$, $C_p$, $C_{c_i}$ & $U_u/\utau$ and $U_p/\utau$; $C_{c_i}$, of one feature & \eqref{eq:advection_height} \\
$\tilde C_p$ & model of $C_p$ from the kernel & \eqref{eq:kernelmodel} \\
$\lambda_0$ & nominal wavelength of a band, in pixels & table~\ref{tab:bands} \\
$\lambda$ & radial wavelength, $2\pi/|k|$ & \eqref{eq:green} \\
$\lameff$ & effective wavelength of a band, $\lambda$ at its mean $|k|$ & table~\ref{tab:bands} \\
$\lambda_x$ & streamwise wavelength of a Fourier mode & \\
$\lambda_{x,\mathrm{eff}}$ & streamwise wavelength of a band, $2\pi$ over its mean $|k_x|$ & table~\ref{tab:bands} \\
$G_s$, $E$ & band filter; energy spectrum $E(k_x,k_z)$ & \eqref{eq:loggabor} \\
$y_a$, $y_{a_u}$, $y_{a_p}$ & advection height, where $U^+ = C_c$, $C_u$, $C_p$ & \eqref{eq:advection_height}, \eqref{eq:heightlaw} \\
$\lameff/2\pi$ & depth of the kernel & \eqref{eq:green} \\
$U_s$ & carrier speed at height $y$; sources: $U_s^+ = \max(U^+, C_u)$, or $\max(U^+, 10)$ & \eqref{eq:weight-height}, \eqref{eq:floor} \\
$\Xi_s$ & indicator function of $U_s$, $y\,\mathrm{d}U_s^+/\mathrm{d}y$ & \eqref{eq:identity} \\
$g$, $\tilde g$, $\kappa_p$ & slope of $C_p$ and of $\tilde C_p$ against $\ln(\lameff)$; $\kappa_p = 1/\tilde g$ & \eqref{eq:identity}, \eqref{eq:kappap} \\
\bottomrule
\end{tabular}
\caption{Notation. $\lp = \nu/\utau$ is the viscous length, $\delta$ the half-height of the channel and $\delta_{99}$ the thickness of the boundary layer; both are called the thickness of the layer.}
\label{tab:notation}
\end{table}

\begin{figure}
\centering
\includegraphics[width=\textwidth]{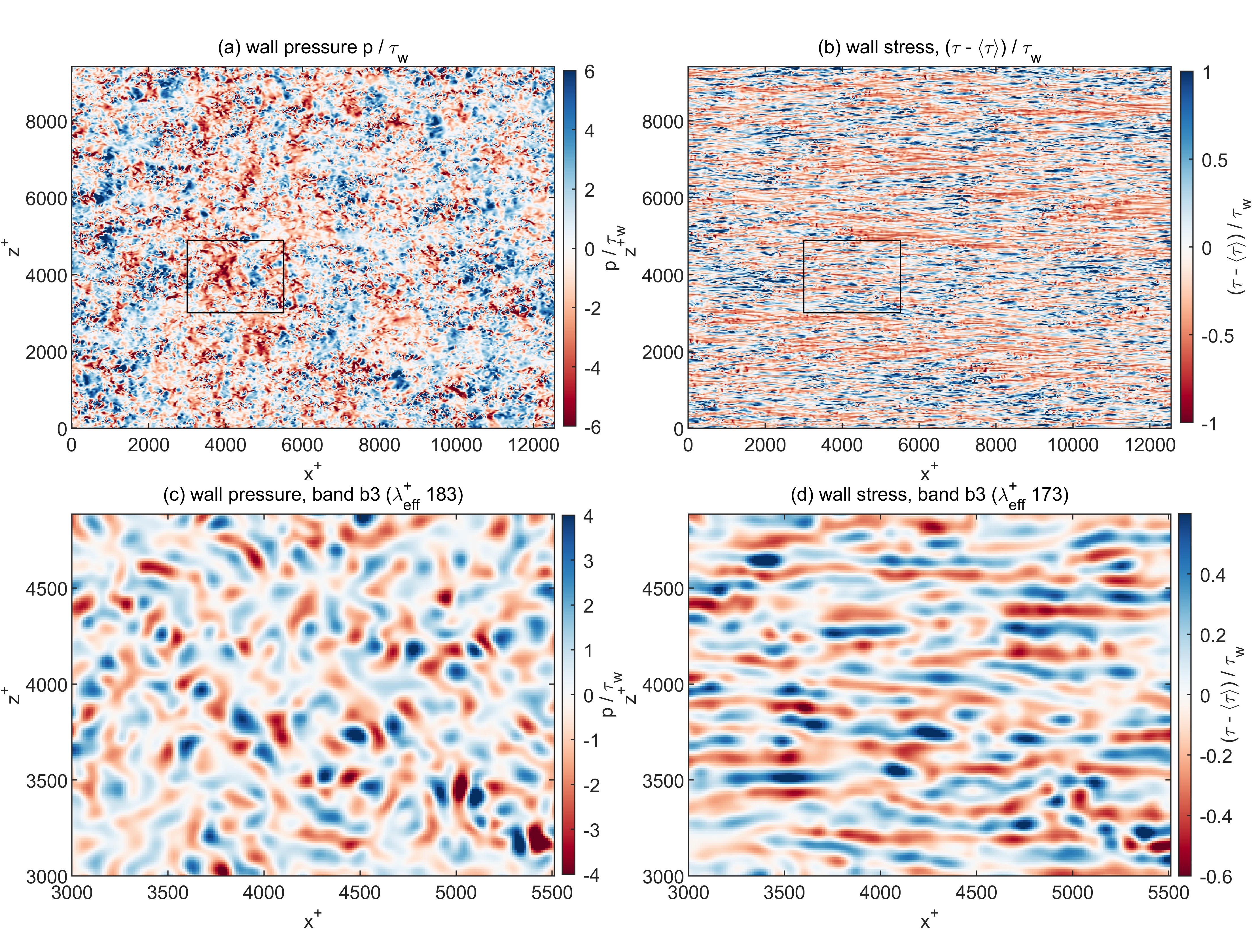}
\caption{One instant of the turbulent channel, over half the streamwise extent of the window. (a) The wall pressure and (b) the wall stress, in units of the mean wall stress. (c), (d) The same band of each, the third ($\lameff^+ = 183$ and $173$).}
\label{fig:fields}
\end{figure}

Figure~\ref{fig:fields} shows the two footprints. The pressure is made of rounder patterns of every orientation, with small ones riding on larger ones (figure~\ref{fig:fields}a). The stress is made of streaks, long along the flow and narrow across it (figure~\ref{fig:fields}b).

The measured celerity does not depend on the formulation of the tracker. The two trackers hold different quantities constant, the brightness and the phase of the pattern, and agree within one per cent on every band of both footprints (figure~\ref{fig:cmap}b, \S\S\ref{sec:coefficient}, \ref{sec:kernel}). They share the images, the bands, the windows and the seeds, so their agreement tests the formulation, not the whole chain. Features are detected on the broadband, with the same criterion for every band and both trackers, and no threshold on the error is applied. The intensity tracker returns a celerity for more than $99.8$ per cent of the features on every band, the phase tracker for $97$ per cent on the finest band and $72$ on the coarsest. The features without a celerity on a band move at the broadband celerity of the others within one per cent, so the loss does not select slow or fast patterns.

The trackers were tested in \citet{miozzi2026part3} on frames of this turbulent channel, with one property imposed at a time, so that the answer is known. A uniform shift, from half a pixel to four, is returned on every band within $0.005$ per cent; with the pair degraded to the coherence of consecutive frames, the median moves by less than $0.4$ per cent on b1--b4 and by up to $1.3$ per cent on b5. A celerity that changes with the scale is returned band by band as its average over the width of the filter: an imposed ratio of two between the coarsest and the finest band comes back as $1.78$ and $1.80$ from the two trackers, a ratio of $1.3$ as $1.24$. The kernel model is passed through the same average before it is compared with the measurement (\S\ref{sec:levelslope}); on the three coarsest pressure bands this changes its slope by one and a half per cent. A celerity that varies along the wall is returned within six per cent in amplitude and placed within two thousandths of its period, unless the window spans a third of the period. A loss of intensity uniform in space biases the celerity by less than one per cent; a loss tied to the local stress biases mainly the coarsest band, by about a fifth when the amplitude falls by a quarter. Whether the evolution of the footprints acts in this way is tested on the channel itself: the band-weighted $k_x$--$\omega$ spectrum, which uses no tracking, meets the trackers within two per cent on b3--b5 (\S\ref{sec:coefficient}).
\section{What sets the speed of stress and pressure wall footprints}\label{sec:carrier}
This section, focusing on the turbulent channel discussed in \S\ref{sec:fields}, examines what the mean convection velocity can reveal about the flow above the wall (\S\S\ref{sec:coefficient}, \ref{sec:kernel}). It seeks to establish, from a statistical perspective, which fluid motions set the convection velocity of each footprint.

\subsection{The stress and the near-wall cycle}\label{sec:coefficient}
\label{sec:dns}
\begin{figure}
	\centering
	\includegraphics[width=\textwidth]{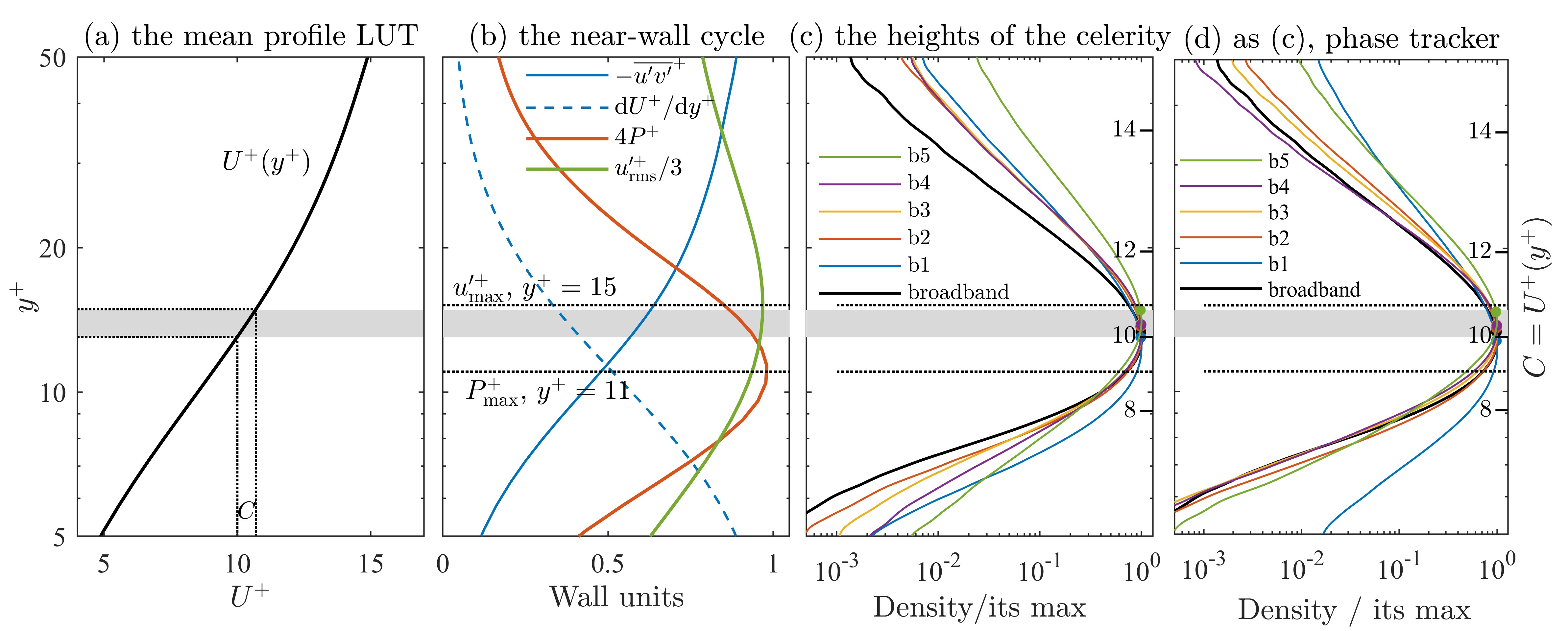}
	\caption{The mean profile, the near-wall cycle and the heights of the
		celerity, on one axis of height. (a) The mean streamwise velocity on a vertical plane of the simulation, used to convert velocities into heights; dotted, the level $U^+ = C_u$ for the range of the medians of $C_u$ over the bands, which gives the advection height, $y_{a_u}^+ = 13$--$15$ (shaded in every panel). (b) The Reynolds shear stress, the mean shear, the production
		(times four) and the r.m.s.\ streamwise fluctuation (divided by three), in
		wall units; dotted, the production peak, $y^+ = 11$, where the shear and
		the Reynolds stress are both one half, and the peak of the fluctuation,
		$y^+ = 15$. (c) The celerity of every feature of the intensity tracker,
		with the global friction velocity, turned into a height,
		$U^+(y_i) = C_{c_i}$, as a density in $\log y^+$, smoothed over $0.01$ decade
		and divided by its maximum, one curve per band and the broadband; dots,
		the median heights. (d) The celerity of every feature of the phase tracker,
		with the global friction velocity, turned into a height,
		$U^+(y_i) = C_{c_i}$, as a density in $\log y^+$, smoothed over $0.01$ decade
		and divided by its maximum, one curve per band and the broadband; dots,
		the median heights; right axis, the value of $C_u$ at each height.
	}
	\label{fig:cycle}
\end{figure}

A coherent structure that spans a range of heights travels at about the mean velocity of that range, weighted by where its energy lies \citep{kim1993,delalamo2009}. We therefore write the celerity of a band in wall units, $C_c = U_c/\utau$, as an average over height of the convection velocity $U_s(y)$ of its carrier,
\begin{equation}
  C_c = \int_0^\infty w_\lambda(y)\,U_s^+(y)\,\mathrm{d}y , \qquad \int_0^\infty w_\lambda\,\mathrm{d}y = 1 ,
  \label{eq:weight-height}
\end{equation}
with a weight $w_\lambda$ set by the carrier of the band. The weight is not measured: the celerity is a single average over it, and it can be read in two ways, which coincide where the mean velocity grows monotonically from the wall. As a height, the average equals the mean velocity at one height, the \emph{advection height},
\begin{equation}
  U^+(y_{a_u}^+) = C_u = U_u/\utau ,
  \label{eq:advection_height}
\end{equation}
and the mean profile serves as a lookup table. As a layer, it is the mean velocity from the wall up to an effective depth.
Here $U_u$ is the celerity of \eqref{eq:closure} for the footprint of the stress. The coefficient $C_u$ is at once the constant of the sensor relation, the celerity in wall units and, through the mean profile, a height from the wall (figure~\ref{fig:cycle}a).

\begin{figure}
\centering
\includegraphics[width=0.95\textwidth]{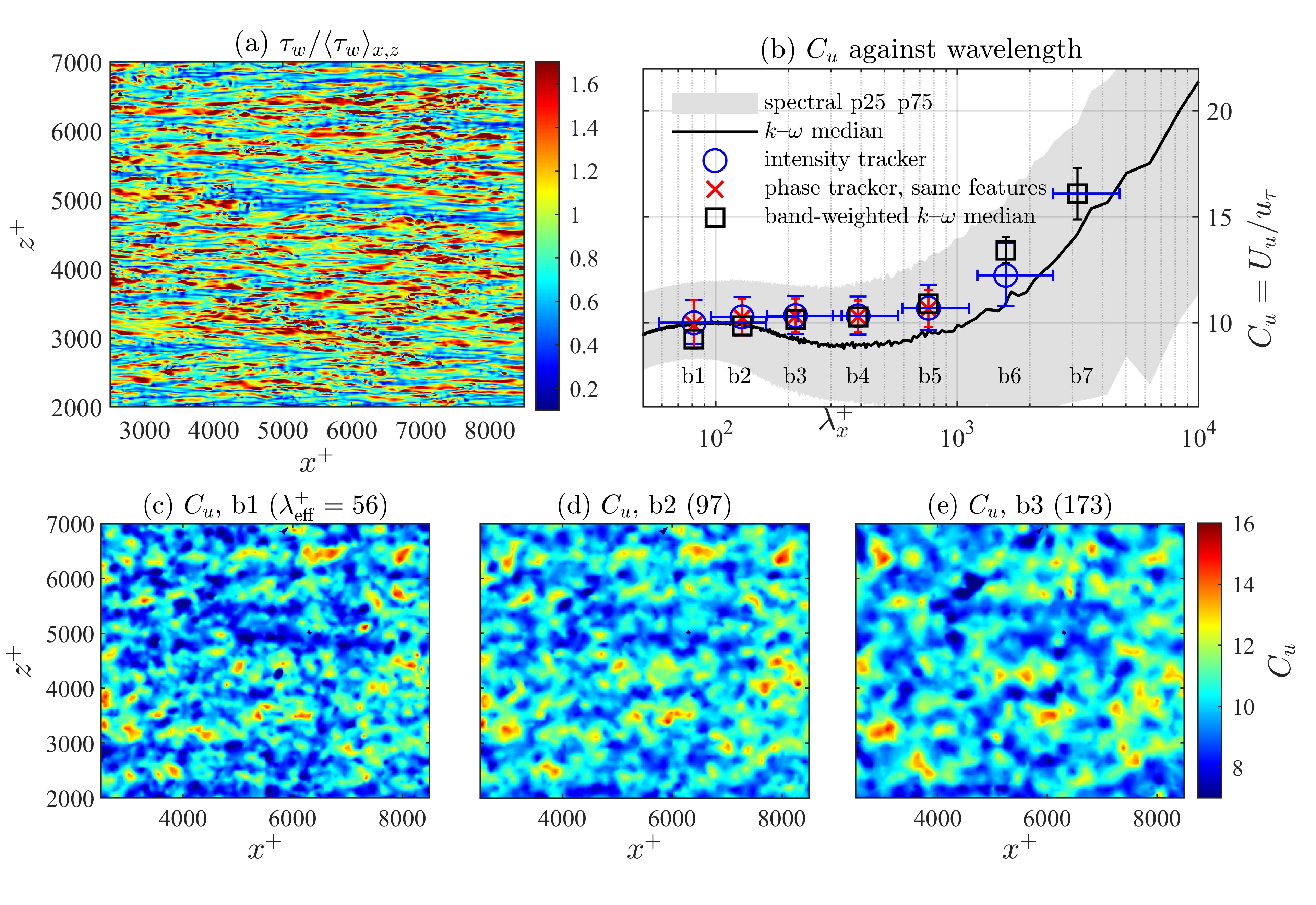}
\caption{The coefficient $C_u$ on the turbulent channel plane. (a) The stress,
$\tau_w/\langle\tau_w\rangle_{x,z}$, on one instant, a window of
$6\,000 \times 5\,000\,\lp$. (b) The convection velocity in wall units (the coefficient $C_u$) against the streamwise wavelength. Solid line: the median of the $k$--$\omega$ energy
at each $k_x$ over the long record, with the shaded band its interquartile range. Squares: the median of the $k$--$\omega$ energy over each band, with the weight $k_x^2|G_s|^2E$; on b6 and b7 the bars mark half a frequency bin of the record. Circles: the
intensity tracker; crosses: the phase tracker on the same features, each
band at its $\lambda_{x,\mathrm{eff}}^+$ and labelled b1 to b5; on b6 the intensity tracker only. Vertical bars: the $25$--$75\,\%$ range of the
celerity of single features, for each tracker in the colour of its markers. Horizontal bars, drawn at the median of the
intensity tracker (on b7 at the square) and common to both trackers: the $25$--$75\,\%$ range of each band in $\lambda_x$, under the weight
$k_x^2|G_s|^2E$ that defines $\lambda_{x,\mathrm{eff}}$ (table~\ref{tab:bands}); they extend further toward long wavelengths,
because an isotropic band in $|k|$ also contains modes with $k_x < |k|$, that is, with $\lambda_x$ longer than $\lambda$. The shaded
band is the spread of the phase speeds present at each wavenumber; it is
wider than that of the trackers, because each of their celerities is
already an average over a window. (c)--(e) $C_u$ on the instant of (a), from the
intensity tracker on a regular grid of seeds two pixels apart, bands b1 to
b3, at pixel resolution.
}
\label{fig:cmap}
\end{figure}

The median of the coefficient $C_u$ in \eqref{eq:advection_height} over all the features of the dataset is close to $10$ on every band, $9.99$ to $10.68$
on the intensity tracker (figure~\ref{fig:cmap}b). The coefficient is
a field, $C_u(x,z,t;\lambda)$, one for each band, with the value $C_{c_i}$ at
each feature; a single value of $C_u$ quoted below is always its median
over the dataset, one per band, formed with the friction velocity of the
mean stress, $\utau$. The phase tracker, on the same features, agrees to within one per cent. On the middle bands the coefficient is nearly constant: on b2--b4 it stays within $0.6$ per cent of $10.3$. These bands, $\lameff^+ = 97$--$341$, span the scales of the near-wall cycle. The change of $C_u$ across the bands, seven per cent, lies at the two ends (figure~\ref{fig:cmap}b). b1 is three per cent lower; b5, $\lameff^+ = 705$, is three and a half per cent higher. The departures at the two ends are much larger than the spread between blocks of the long dataset, below half a per cent on every band, so they are not an effect of the sampling.

The $k_x$--$\omega$ spectrum uses no tracking and checks the trackers independently. The two can be compared because they share a weight. Over a short interval, the displacement that best matches a window is a mean of the phase speeds $\omega/k_x$ of its modes, each weighted by $k_x^2$ times its energy \citep{renard2015}. After the band filter this weight is $k_x^2|G_s|^2E$, the weight that defines $\lambda_{x,\mathrm{eff}}$ (table~\ref{tab:bands}). The squares in figure~\ref{fig:cmap}(b) average the spectrum over each band with this weight. The line reads it at single wavelengths, with no band weight, and lies lower on the middle bands. The squares meet the trackers within two per cent on b3--b5. What remains is how the average counts: the trackers give each feature one vote, the spectrum weights each mode by its energy. On b1 and b2 the energetic patterns are the slow ones, and the spectrum lies eight and four per cent lower (appendix~\ref{app:weighting}).
Beyond b5 the celerity grows: $12.2$ on the tracker and about $13$ on the spectrum on b6, about $16$ on the spectrum on b7. Skin-friction events at larger scales convect faster, toward the mean velocity of the logarithmic region \citep{hutchins2011three}; b6 and b7 show the start of this rise. 

Figure~\ref{fig:cmap}(c--e) shows the celerity as a field, from one pair of frames. It varies by about $\pm 8$ per cent around the median of each band, in patches about as large as the window of the tracker, the smallest scale the map can resolve. The patches are nearly round, while the streaks of the stress are eight times longer than wide, and the celerity is only weakly correlated with the stress beneath: $r = 0.16$--$0.24$ with the stress averaged over the window, the higher stress moving slightly faster. A local estimate therefore averages over many patches, which sets the size of the tiles in \S\ref{sec:localread}.

Supplementary Movies~1 and~2 show the trajectories of the features of the stress and of the pressure, coloured by their signed spanwise celerity $W_c$, beside the velocity and the pressure, on a detail of the turbulent channel in the frame of the simulation grid, which moves downstream at about $9\,\utau$.

The footprint is taken at $y^+ = 0.22$, where the mean velocity is a fifth of the friction velocity; its pattern travels fifty times faster. Through \eqref{eq:advection_height}, the median $C_u \approx 10$ is the mean velocity at $y^+ = 13$--$15$ on every band (figure~\ref{fig:cycle}a). This advection height falls within the near-wall cycle: between the peak
of turbulence production, at $y^+ \approx 11$, where it draws energy from
the mean flow, and the peak of the streamwise fluctuation, at
$y^+ \approx 15$ (figure~\ref{fig:cycle}b). Equivalently, it is the mean velocity of the buffer layer, averaged from the wall to $y^+ \approx 30$--$40$. Both readings give one moment of the weight $w_\lambda$, which many weights share. The match shows that the celerity is consistent with the near-wall cycle, not where its carrier lies.

$U_u\approx 10 \utau$ is the classical speed of near-wall perturbations \citep{kim1993}, and the speed of the mode of the near-wall cycle in the resolvent analysis of pipe flow of \citet{mckeon2010critical}, whose energy peaks at $y^+ \approx 15$--$20$.

The same interpretation can be extended feature by feature (figure~\ref{fig:cycle}c). The normalised probability density function (PDF) of their heights, $U^+(y_i) = C_{c_i}$, shows that half of the features lie between $y^+ \approx 11$ and $17$, and the most frequent height is $13$ to $14$ on every band. Below the production peak the distribution falls rapidly; above the peak of the fluctuation it falls slowly, into the logarithmic region. The PDFs of the results obtained by the intensity tracker differ between bands only at the tails: the coarsest reaches higher, the finest lower. With the phase tracker, the PDFs of the broadband and of b2--b5 nearly collapse, and the advection height depends little on the scale over the resolved range. One median of $C_u$ per band is therefore a representative central value of that band; normalising each feature by the global or by the local $\utau$ changes that median by less than half a per cent.  

\subsection{The pressure and the kernel}\label{sec:kernel}
\label{sec:mean}
\begin{figure}
\centering
\includegraphics[width=0.6\textwidth]{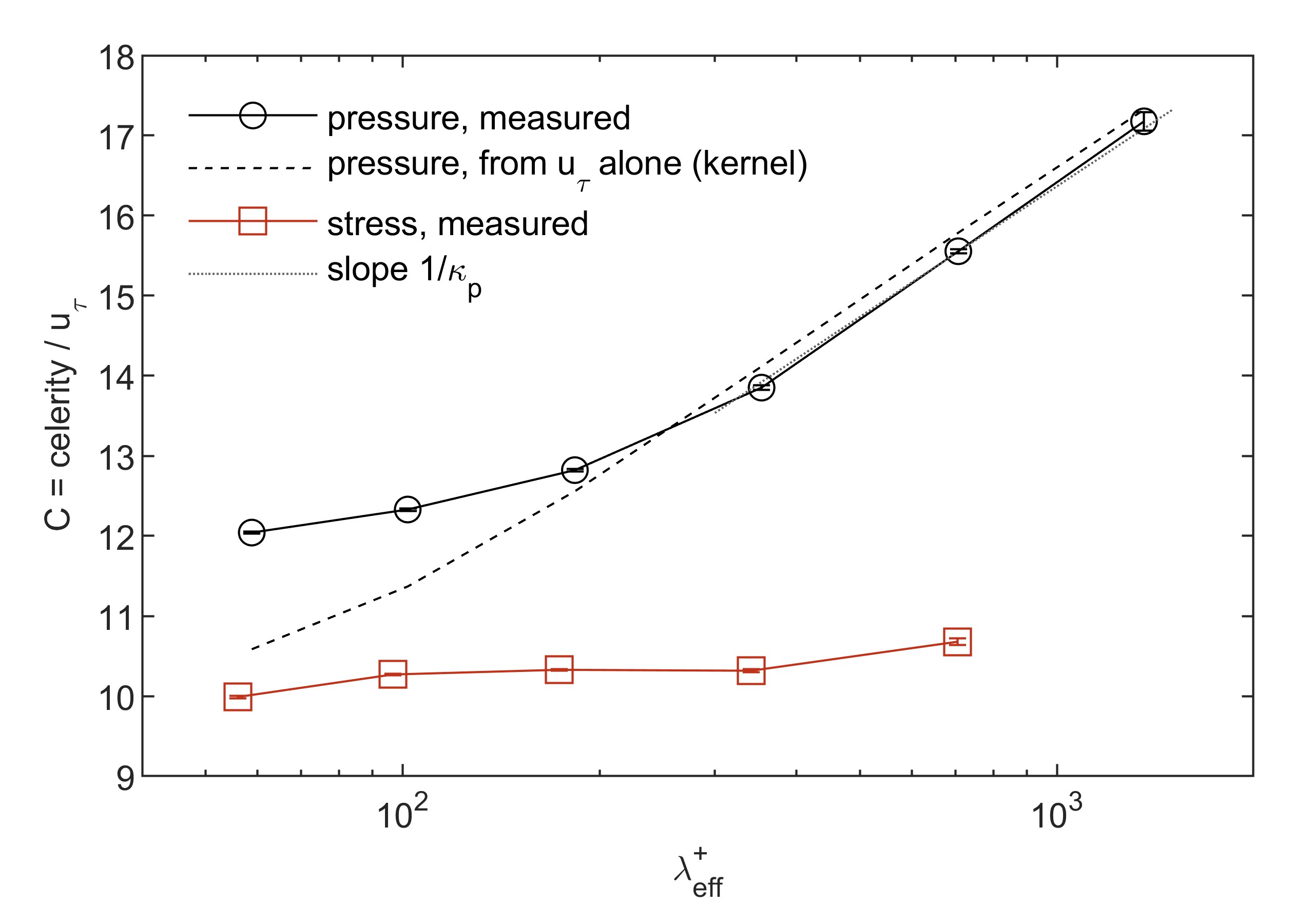}
\caption{The celerity of the two footprints against the effective wavelength, measured on the same turbulent channel with the same tracker: the pressure (black) grows with the slope $1/0.425$ (dotted) on the coarse bands, the stress (red) stays at the speed of the near-wall cycle. Dashed, the celerity of the pressure predicted by the kernel from the friction velocity alone and averaged over each band, with the inner profile of a smooth wall in canonical conditions (\S\ref{sec:utau}). Bars, $\pm$ one standard deviation between the eight blocks of the long dataset, mostly smaller than the markers.}
\label{fig:cf}
\end{figure}

The pressure is tracked with the same settings, on the same pixels and instants as the stress. Its celerity grows with the scale, from $C_p = U_p/\utau = 12$ on the finest band to $17$ on the coarsest, while that of the stress stays near $10$ on every band (figure~\ref{fig:cf}). Unlike the stress, the pressure thus gives a different height for each scale, and the growth of its celerity carries the logarithmic law of the mean flow (\S\ref{sec:utau}). The two trackers agree within one per cent on every band. An estimate weighted by the energy of the field, such as the space--time correlation, agrees with them on the coarse bands and is slower on the fine ones, where the energetic patterns are the slow ones (appendix~\ref{app:weighting}).

\label{sec:heightlaw}
Unlike that of the stress, the weight $w_\lambda$ of the pressure is known: the Poisson equation sets it. The pressure obeys
\begin{equation}
  \nabla^2 p = -\rho\,\frac{\partial u_i}{\partial x_j}\frac{\partial u_j}{\partial x_i}
  = \underbrace{-2\rho\,\frac{\mathrm{d}U}{\mathrm{d}y}\frac{\partial v}{\partial x}}_{\text{rapid}}
    \;\underbrace{-\;\rho\,\frac{\partial u_i'}{\partial x_j}\frac{\partial u_j'}{\partial x_i}}_{\text{slow}} ,
  \label{eq:poisson}
\end{equation}
whose right-hand side $S$, the sources, has a rapid part, the mean shear acting on the fluctuations, and a slow part, the fluctuations acting on themselves. At the wall, each Fourier mode $\boldsymbol{k} = (k_x, k_z)$ of the pressure $p_w$ collects the sources through the Green function of the problem; neglecting the viscous term of the wall condition,
\begin{equation}
  \hat p_w(\boldsymbol{k}) = -\frac{1}{|k|}\int_0^\infty \hat S(\boldsymbol{k}, y)\, \mathrm{e}^{-|k|y}\, \mathrm{d}y ,
  \label{eq:green}
\end{equation}
A source at height $y$ reaches the wall mode $|k|$ attenuated by $\mathrm{e}^{-|k|y}$, instantaneously and without a phase shift \citep{kraichnan1956,kim1989,anantharamu2020}. Any phase between the wall and the flow therefore comes from the sources, and their convection sets the celerity. A uniform layer of sources contributes from a mean depth $1/|k| = \lambda/2\pi$: the larger the scale, the deeper the pressure reaches into the flow. The neglected viscous term, set by the divergence of the wall stress, changes the celerity by about one per cent at most, on the finest bands.

\begin{figure}
	\centering
	\includegraphics[width=\textwidth]{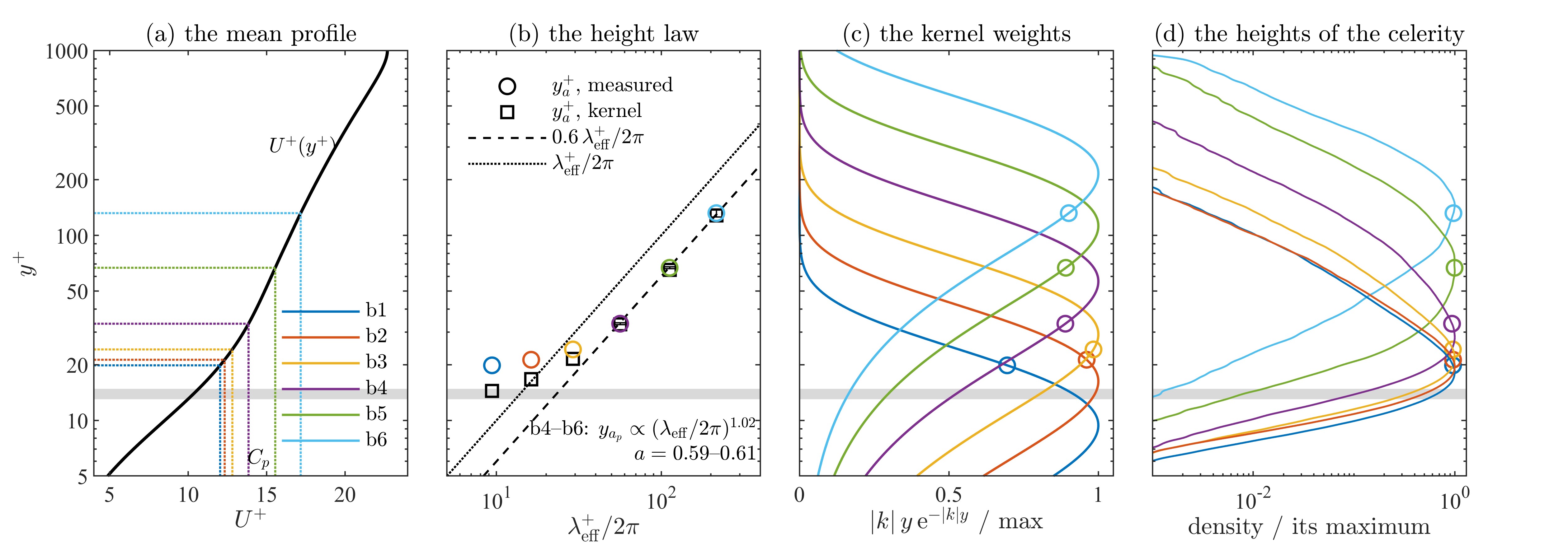}
	\caption{The heights of the pressure celerity, on one axis of height, in parallel with figure~\ref{fig:cycle} for the stress. (a) The mean streamwise velocity of the turbulent channel, joined above $y^+ = 120$ to the mean profile of the database, used to convert velocities into heights; dotted, the level $U^+ = C_p$ for the median of each band, which gives its advection height $y_{a_p}$. (b) The height law \eqref{eq:heightlaw}: the advection height of each band against the depth of the kernel, measured (filled) and from the kernel model \eqref{eq:kernelmodel} converted into a height (open squares); dashed, $0.6\,\lameff/2\pi$; dotted, $\lameff/2\pi$; bars on b4--b6 as in figure~\ref{fig:cf}; the fit over b4--b6 gives the exponent $1.02$ and $a = 0.59$--$0.61$. (c) The weight of \eqref{eq:kernelmodel} for each band, per unit $\ln y$, $|k|\,y\,\mathrm{e}^{-|k|y}$, divided by its maximum, which lies at $\lameff/2\pi$; dots, the advection heights. (d) The celerity of every feature of the intensity tracker, with the global friction velocity, turned into a height, $U^+(y_i) = C_{c_i}$, as a density in $\log y^+$, smoothed over $0.01$ decade and divided by its maximum, one curve per band; dots, the median heights; right axis, the value of $C_p$ at each height. Shaded in every panel, the advection heights of the stress, $y_{a_u}^+ = 13$--$15$. The first three bands are set by the floor of the convection velocity and by the buffer layer, and share one height; from the fourth on, the height follows the kernel.}
	\label{fig:heightsp}
\end{figure}

Read through the mean profile, the celerity of each band gives its advection height, $U^+(y_{a_p}) = C_p$ (figure~\ref{fig:heightsp}a). On the finest bands it lies in the buffer layer, a little above that of the stress. From the fourth band on it leaves the buffer layer and grows in proportion to the depth of the kernel (figure~\ref{fig:heightsp}b),
\begin{equation}
  y_{a_p} \simeq a\,\frac{\lameff}{2\pi}, \qquad a \approx 0.6 .
  \label{eq:heightlaw}
\end{equation}
Three bands, over a factor of four in wavelength, support this law; they cannot by themselves tell it from a local trend (\S\ref{sec:limits}). The kernel reproduces it. If the sources at each height travel at a speed $U_s(y)$ and have the same strength at every height, adding coherently over the depth of the kernel, the celerity of a band is the average of $U_s$ with the kernel as weight, that is \eqref{eq:weight-height} with $w_\lambda = |k|\,\mathrm{e}^{-|k|y}$:
\begin{equation}
  \tilde C_p(k) = \int_0^\infty U_s^+(y)\, |k|\, \mathrm{e}^{-|k|y}\, \mathrm{d}y .
  \label{eq:kernelmodel}
\end{equation}
We call \eqref{eq:kernelmodel} the \emph{kernel model of the celerity}, or simply the kernel model. If the sources travel with the mean flow, $U_s = U$, and the profile is logarithmic, the average is exact: it equals the mean velocity at $y = \mathrm{e}^{-\gamma}/|k|$, with $\gamma$ the Euler constant (appendix~\ref{app:identity}). The height is then the same fraction of the depth of the kernel at every scale, $a = \mathrm{e}^{-\gamma} = 0.56$. Self-similar sources of the logarithmic layer, like the attached eddies of \citet{townsend1976}, would give this proportionality; it corresponds to the critical layer of the mode in the sense of \citet{mckeon2010critical}, and the logarithmic law of \citet{panton1974} for the convection velocity implies it (\S\ref{sec:utau}). The measured $a$ is slightly larger, because near the wall the sources move faster than the mean flow.

With $U_s = U$ the model is a few per cent slower than the measurement on the coarse bands. Near the wall, patterns travel at about ten friction velocities where the mean flow is slower \citep{kim1993}: the sources there move faster than the fluid around them, and the wall pressure inherits their speed \citep{Yang_2022}. We assume that the sources travel with the fluctuations that make them, and bound their speed from below by the celerity of the stress, the speed of the near-wall cycle found in \S\ref{sec:coefficient}:
\begin{equation}
  U_s^+ = \max(U^+, C_u) .
  \label{eq:floor}
\end{equation}
We call this lower bound the floor. It need not be chosen: measured by the same tracker on the same flow, $C_u = 10.32$ on this channel, it leaves the model with no adjustable constant. The value usually assumed, $C_u = 10$ \citep{kim1993}, changes the coarse bands by at most half a per cent (table~\ref{tab:kernelmodels}). With the convection velocity measured in the flow in place of $U_s$, the model changes by less than two per cent (appendix~\ref{app:assumptions}). The floor adds speed near the wall, and raises $a$ from $0.56$ to $0.59$, closer to the measured value.

With the floor set to the measured celerity of the stress, the model reproduces the three coarsest bands within its uncertainty, two to three per cent: a floor of nine or eleven friction velocities moves the comparison by up to two per cent, the band weight $k_x^2|G_s|^2E$ in place of $|G_s|^2E$ by three, and the space--time correlation in place of the median by up to two (table~\ref{tab:budget}). The residual, about one per cent on both channels (table~\ref{tab:kernelmodels}), is smaller than that uncertainty and does not make the model exact. The two comparisons differ in status. On this channel the model is a constrained reconstruction: its floor is the celerity of the stress of the same flow, and its two assumptions were selected here. On the second channel, with its own mean profile and stress celerity and no choice made again, it is a test of consistency. Where the mean profile is given and no wall data are used, in the boundary layer and at $\Ret = 5200$, it is a prediction (\S\ref{sec:reach}).
\begin{table}
{\footnotesize\setlength{\tabcolsep}{4pt}
\begin{center}
\begin{tabular}{llccc|ccc}
\hline
 & & \multicolumn{3}{c|}{channel, $\Ret = 1000$} & \multicolumn{3}{c}{second turbulent channel, $\Ret \approx 930$} \\
speed of the sources $U_s$ & sum & b4 & b5 & b6 & b4 & b5 & b6 \\
\hline
measured $C_p$ & & $13.85$ & $15.55$ & $17.18$ & $13.87$ & $15.49$ & $16.82$ \\
\hline
$U$ & coherent & $-5.8$ & $-2.8$ & $-1.5$ & $-6.4$ & $-2.9$ & $-1.0$ \\
$\max(U^+, C_u)$ & energy & $-9.5$ & $-10.0$ & $-9.5$ & $-9.8$ & $-10.0$ & $-8.9$ \\
$\max(U^+, 10)$ & coherent & $+0.8$ & $+0.3$ & $-0.1$ & $+0.3$ & $+0.2$ & $+0.7$ \\
$\max(U^+, C_u)$ & coherent & $+1.2$ & $+0.5$ & $+0.1$ & $+0.8$ & $+0.5$ & $+0.8$ \\
\hline
\end{tabular}
\end{center}}
\caption{The celerity of the three coarsest pressure bands given by the kernel model \eqref{eq:kernelmodel}, error of the model in per cent of the measured value, $100\,(\tilde C_p - C_p)/C_p$; on the channel the spread of $C_p$ between blocks is $0.2$ per cent on b4 and b5 and $0.7$ on b6, for four choices of the speed of the sources and of their sum. $C_u$ is the celerity of the stress measured by the same tracker on the same dataset, the median of its five bands, $10.32$ and $10.33$; with it the model has no adjustable constant. Each channel uses its own mean profile, kernel $\mathrm{e}^{-|k|y}$ to the centreline. The model is averaged over each band with the weight of the measurement, $|G_s|^2E$, on the spectrum of the same channel (\S\ref{sec:levelslope}).}
\label{tab:kernelmodels}
\end{table}
Both assumptions of the model are needed: with sources adding in energy rather than coherently, or weighted by the rapid term alone, the celerity is nine to sixteen per cent low. The model is therefore a kinematic closure selected by the data, not derived from the dynamics of the sources. The celerity constrains the two assumptions without identifying them: it allows source strengths that vary little with height, and sources correlated at least over the depth of the kernel, as wall-attached motions spanning the layer below them would be (appendix~\ref{app:assumptions}). A full test needs the slow sources as well, from three-dimensional fields.

On the finer bands the model is slower than the trackers. There it follows the energy-weighted celerity instead: the coherent sum of the model weights the energetic patterns, while the median over features also counts the weak, faster ones (appendix~\ref{app:weighting}).

The kernel also places the correlation of the wall pressure with the flow above. On the planes above the wall, the correlation of the third to the fifth band with the streamwise velocity is strongest near the peak of the kernel weight, $\lameff/2\pi$ (figure~\ref{fig:heightsp}c). This agrees with \citet{baars2024}, who find the coherence of the wall pressure with the streamwise velocity largest at $\lambda_x/y \approx 14$ and $\lambda_x/\lambda_z \approx 2$ at every Reynolds number. For such modes $\lambda = \lambda_x/\sqrt5$, so the peak lies at $\lambda/y \approx 2\pi$, the depth of the kernel. The coherence peak and the advection height are different observables, so the agreement is one of consistency.

\section{The friction velocity from the pressure celerity}\label{sec:utau}
\subsection{The logarithmic law and its constant}\label{sec:levelslope}
The friction velocity can be obtained from the celerity of the pressure, without its amplitude. Two tools are used, in opposite directions. The kernel model of the celerity, \eqref{eq:kernelmodel}, goes from the flow to the wall: from the mean profile and the floor it predicts the celerity of the pressure bands, and needs no wall data. On contrary, the \emph{slope estimator} of $\utau$ goes from the wall to the flow: from the measured slope of the pressure celerity it returns the friction velocity, with a constant that the kernel model computes once. If the celerity of each band of the logarithmic layer is the mean velocity at the height $y_{a_p}$ of \eqref{eq:heightlaw}, and the mean velocity there is logarithmic, $U^+ = \kappa^{-1}\ln y^+ + B$ with $\kappa$ the von K\'arm\'an constant, then
\begin{equation}
  U_p = \utau \Bigl[ \frac{1}{\kappa} \ln \frac{a\,\lameff\,\utau}{2\pi\nu} + B \Bigr] ,
  \qquad
  \frac{\mathrm{d}U_p}{\mathrm{d}\ln(\lameff)} = \frac{\utau}{\kappa} .
  \label{eq:slope}
\end{equation}
The slope does not depend on the constants $a$ and $B$: the celerity of the pressure grows with the logarithm of the scale, at a rate set by the friction velocity alone. Equation \eqref{eq:slope} is, in another notation, the overlap law that \citet{panton1974} postulated for the convection velocity of the wall pressure. They fixed its constants by analogy with the friction law of the mean profile. Here the law is measured band by band on the tracked patterns, and inverted to estimate the friction velocity.

\begin{figure}
\centering
\includegraphics[width=\textwidth]{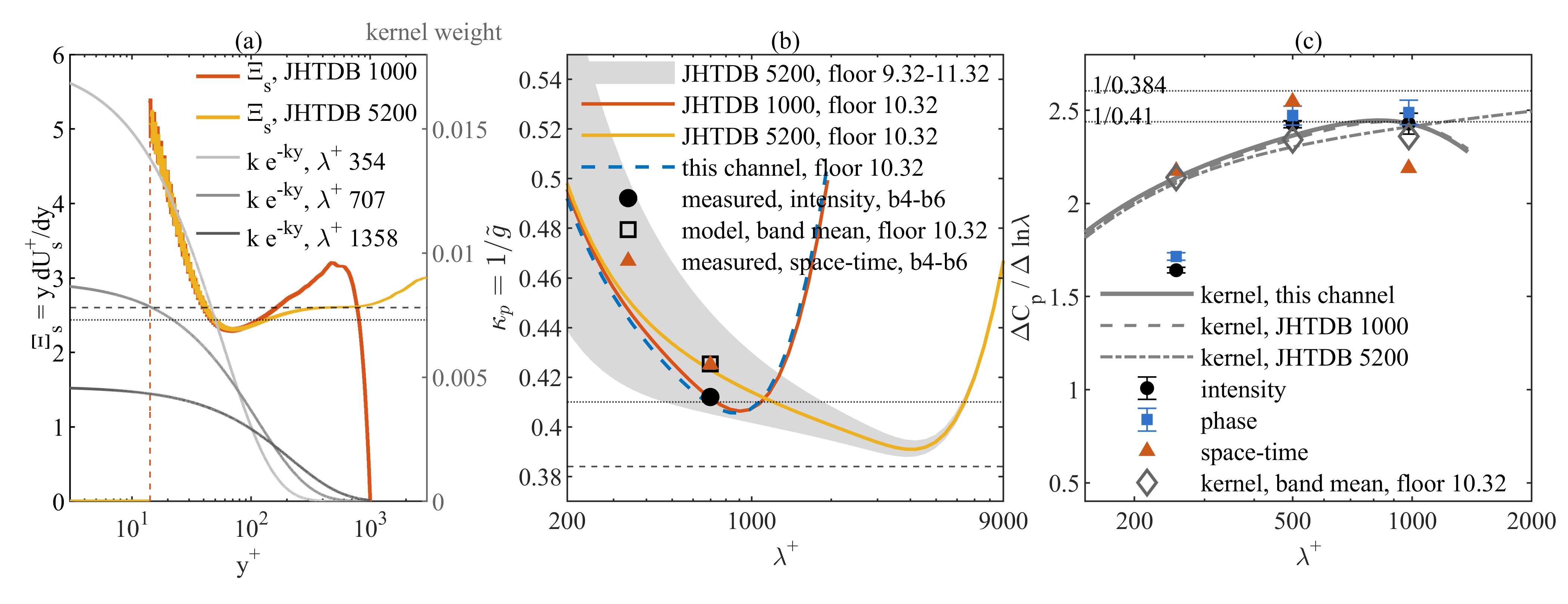}
\caption{The constant of the slope and the measured slope. (a) The indicator function of the convection velocity, $\Xi_s = y\,\mathrm{d}U_s^+/\mathrm{d}y$ with $U_s^+ = \max(U^+, 10.32)$, for the mean profiles of the database at $\Ret = 1000$ and $5200$ (left axis); dashed vertical, the height of the floor, $y^+ \approx 14$, below which $\Xi_s = 0$; and the normalised kernel weights $|k|\,\mathrm{e}^{-|k|y}$ of the three coarsest bands (right axis, grey); dotted and dashed, $1/0.41$ and $1/0.384$. The slope $\tilde g$ is the average of $\Xi_s$ under each weight, \eqref{eq:identity}. (b) $\kappa_p = 1/\tilde g$ against $\lambda^+$, for the mean profiles of the database at $\Ret = 1000$ and $5200$ and for the profile of this dataset (dashed), with the measured floor $10.32\,\utau$; shaded, a floor one friction velocity lower or higher at $\Ret = 5200$; the dot and the triangle, the measured values over the three coarsest bands, $\lameff^+ = 354$--$1358$, for the intensity tracker and the space--time correlation; the square, the model averaged over the bands with the measured floor, $0.425$. Each curve rises where the kernel reaches the centreline. (c) The local slope between neighbouring bands, $\Delta C_p/\Delta\ln(\lameff)$, at the geometric mean of their wavelengths, for the intensity tracker and the space--time correlation over the long dataset, and for the phase tracker over the first $124$ pairs, for which no long record was tracked (the two trackers are compared in \citealp{miozzi2026part3}), with jackknife errors for the trackers, taken on each slope, so that the correlation between bands is included (over consecutive blocks, which share the large structures, so a lower bound); neighbouring slopes share a band and are not independent; grey, the same slope of the kernel model at the floor $10.32\,\utau$, over a factor two in wavelength as between the bands, for the profile of this dataset and for the mean profiles of the database at $\Ret = 1000$ and $5200$; diamonds, the pair slopes of the model averaged over the bands, floor $10.32\,\utau$.}
\label{fig:constant}
\end{figure}

The slope in \eqref{eq:slope} need not be $1/\kappa$, because the kernel also reaches below the logarithmic layer. The kernel model, \eqref{eq:kernelmodel}, gives the slope without assuming a logarithmic profile. Its derivative with respect to $\ln\lambda$, after an integration by parts, gives (appendix~\ref{app:identity})
\begin{equation}
  \tilde g = \frac{\mathrm{d}\tilde C_p}{\mathrm{d}\ln(\lambda)} = \int_0^\infty \Xi_s(y)\, |k|\, \mathrm{e}^{-|k|y}\, \mathrm{d}y ,
  \qquad
  \Xi_s = y\,\frac{\mathrm{d}U_s^+}{\mathrm{d}y} .
  \label{eq:identity}
\end{equation}
The slope is the kernel average of $\Xi_s$, the local slope of $U_s^+$ against $\ln y$, known as the \emph{indicator function} \citep{osterlund2000} (figure~\ref{fig:constant}a). On a logarithmic profile $\Xi_s$ equals $1/\kappa$ at every height, and so does its average. The real $\Xi_s$ varies with height: it is zero below the floor, $y^+ \approx 14$, where $U^+ = C_u$, three to five in the buffer layer, about $2.4$ from $y^+ = 50$ to $150$, and $1/0.384$ only above $y^+ \approx 300$ \citep{lee2015direct}. On the coarse bands at $\Ret = 1000$ the kernel covers all these heights. The zero and the excess of the buffer layer nearly cancel, and the average is about $1/0.41$. This is consistent with the constant of \citet{panton1974} being close to, but not equal to, $1/\kappa$.

The slope estimator is therefore
\begin{equation}
  \utau = \kappa_p\,\frac{\mathrm{d}U_p}{\mathrm{d}\ln(\lameff)} ,
  \qquad
  \kappa_p = 1/\tilde g ,
  \label{eq:kappap}
\end{equation}
with $\kappa_p$ an effective coefficient of the kernel and of the near-wall layer, which depends on the wavelengths of the bands (figure~\ref{fig:constant}b). The floor is the measured celerity of the stress, $10.32\,\utau$, as in the model of \S\ref{sec:kernel}. On the three coarsest bands, $\lameff^+ = 354$--$1358$, with the model read at the effective wavelength of each band, $\kappa_p$ is $0.419$ for the mean profile of the database at $\Ret = 1000$. At a given $\lambda^+$ it changes by less than two per cent between $\Ret = 1000$ and $5200$. Along the wavelength it falls slowly, from $0.43$ near $\lambda^+ = 500$ to $0.39$ near $4000$ (table~\ref{tab:kappap}), and it rises steeply where the kernel reaches the centreline. The constant is set by inner features of the indicator function $y\,\mathrm{d}U^+/\mathrm{d}y$: its excess in the buffer layer and its dip below $1/\kappa$ between $y^+ = 50$ and $150$; it hardly depends on the logarithmic law assumed (appendix~\ref{app:identity}). A model and a measurement of a band celerity are compared here through the same operator: the model is averaged over each band with the filter and the weight of the measurement, on the spectrum of the same field. The comparison is sensitive to this choice in proportion to the growth of the celerity with the scale: a weight that moves the centre of a band by $\delta\ln\lambda$ moves its celerity by $\delta C/C \approx (g/C)\,\delta\ln\lambda$, which vanishes for the stress and is about $0.16\,\delta\ln\lambda$ for the coarse bands of the pressure. The slope is less sensitive than the level, since bands of constant relative width shift together in $\ln\lambda$; only the curvature of $\tilde C_p$ across them is left. What cannot be transferred to the model is the statistic over the features, the median, which is not a weighted average; it remains as the difference between the tracker and the correlation (table~\ref{tab:budget}). The constant moves by about five per cent for each friction velocity of the floor. Averaged over each band, it is $0.425$, and we use $\kappa_p = 0.425$. The constant $\kappa_p$ is thus tied to the pattern of the stress. Read the other way, \eqref{eq:kappap} is a Clauser fit with the wavelength in place of the distance from the wall: it gives the friction velocity from the wall images, and the mean profile enters only through $\kappa_p$, computed once on a canonical smooth wall. This inner profile, the mean velocity profile near the wall, where it scales in wall units, is the one input the estimate takes from outside the flow; under a pressure gradient it changes with $p^+$, and $\kappa_p$ with it (\S\ref{sec:limits}).

Figure~\ref{fig:constant}c tests the slope estimator band by band. On the three coarsest bands, over the long dataset, the celerity of the intensity tracker grows by $g = 2.43$. With $\kappa_p = 0.425$ it returns $1.035$ of the friction velocity, and the space--time correlation, which weights the energetic patterns (appendix~\ref{app:weighting}), $1.000$; on the first $124$ pairs both trackers return $1.05$. The correlation meets the slope of the kernel; the tracker lies three and a half per cent above it. The skin friction coefficient goes with the square. 

Two conditions hold. The wavelength must be the radial one, on which the kernel acts: with the streamwise wavelength the slope is ten per cent higher and differs between the pairs of bands. The frame interval must be short, $\delta t^+ \lesssim 5$: over longer intervals the short-lived part of each band decorrelates first, more so on the finer bands, and the slope falls, by $5.5$ per cent at $\delta t^+ = 10.4$. In an experiment, $\delta t$ can be set from a first guess of $\utau$, from a friction law, and checked afterwards: two intervals that give the same slope confirm the choice.

The stress has no such law: its celerity hardly grows with the scale, and it carries the friction velocity in its level, through the coefficient $C_u$ (\S\ref{sec:coefficient}). Conversely, the friction velocity of the mean stress, the inner profile of a smooth wall and the kernel model predict the celerity of the three coarsest bands of the pressure within two per cent (figure~\ref{fig:cf}, dashed).

\subsection{Tests of the slope estimator}\label{sec:reach}
The slope estimator needs a canonical inner profile and kernels whose depth, $\lameff/2\pi$, stays well below the thickness of the layer; in this paper, it relies on three bands. Three cases test it: higher Reynolds numbers, through the model; the boundary layer, where the coarse bands reach the edge; and a second turbulent channel that played no part in building the constant.

The kernel model needs only the mean profile and the floor, no wall images, so it can be evaluated where no wall data exist. With the mean profiles of the database at $\Ret = 1000$ and $5200$ and the same floor, it gives the same celerity at the same $\lambda^+$, within half a per cent up to $\lambda^+ \approx 1900$ (table~\ref{tab:predict}). There the kernels weigh only the inner profile, and at the higher Reynolds number the model extends the same law to coarser bands: five in the logarithmic layer instead of two. The channel at $\Ret = 5200$ is not time resolved, and the model is untested on bands that reach the outer layer, so these celerities are a prediction.
\begin{table}
{\footnotesize\setlength{\tabcolsep}{4pt}
\begin{center}
\begin{tabular}{lcccccccc|c}
\hline
$\lambda^+$ & 59 & 118 & 236 & 472 & 944 & 1888 & 3776 & 7552 & bands in log layer \\
\hline
$\Ret = 1000$ & 10.74 & 11.63 & 12.95 & 14.49 & 16.16 & 17.77 &       &       & 2 \\
$\Ret = 5200$ & 10.73 & 11.61 & 12.92 & 14.45 & 16.08 & 17.78 & 19.53 & 21.26 & 5 \\
\hline
\end{tabular}
\end{center}}
\caption{The celerity of the pressure predicted by the kernel model (coherent sources, $U_s^+ = \max(U^+, C_u)$ with $C_u = 10.32$, the celerity of the stress of the first channel, taken as independent of $\Ret$; kernel $\mathrm{e}^{-|k|y}$ to the centreline) from the mean profiles of the database, at wavelengths doubling from the finest band of \S\ref{sec:data}. Right, the number of bands whose advection height lies in the logarithmic layer, $30 \le y_{a_p}^+ \le 0.15\,\Ret$. These values are predictions.}
\label{tab:predict}
\end{table}

\begin{figure}
\centering
\includegraphics[width=0.45\textwidth]{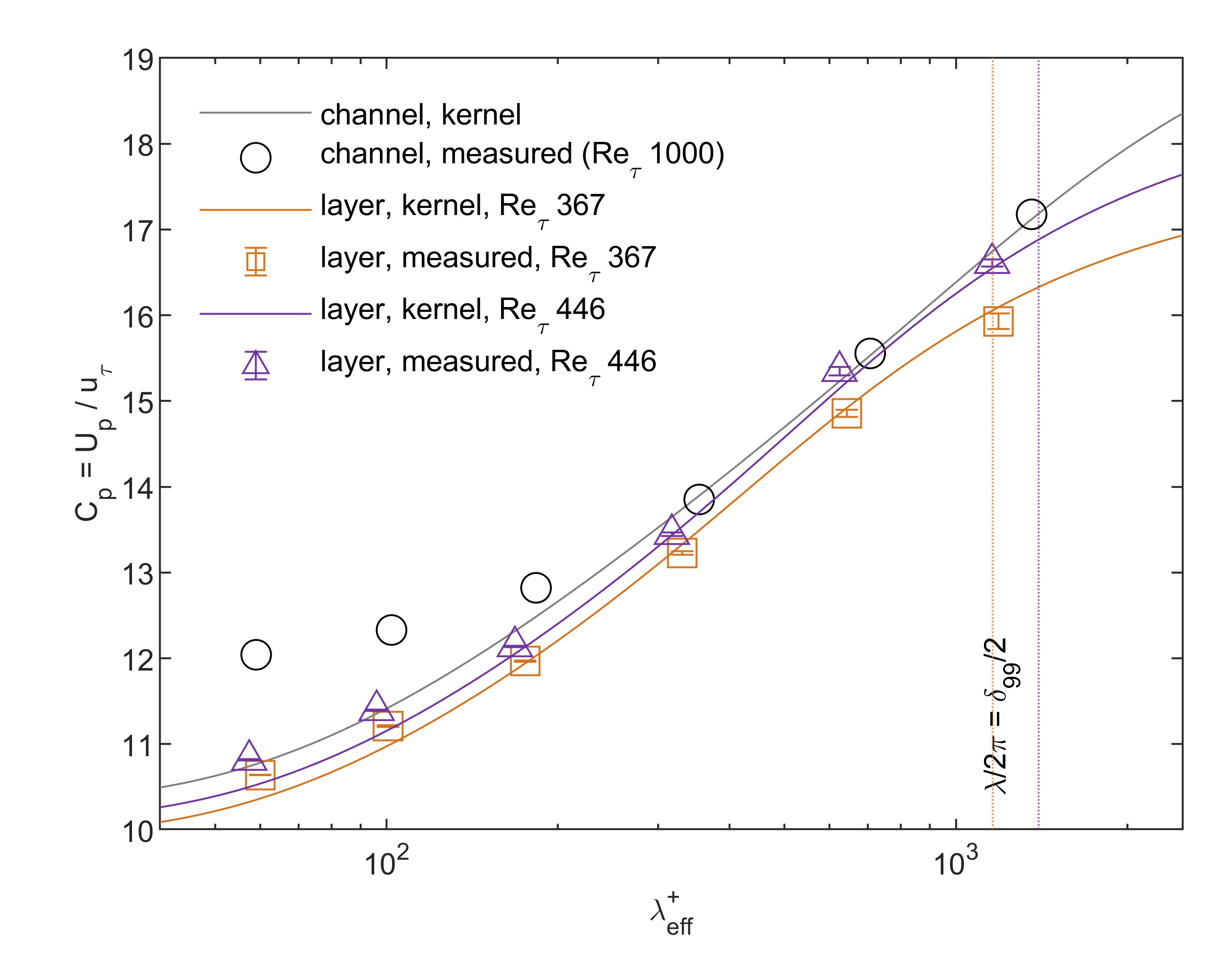}
\caption{The second flow. The celerity of the pressure of the transitional boundary layer against the effective wavelength, in its two windows (squares, $\Ret = 367$; triangles, $446$), with the kernel model built from the mean profile of each window and sources inside the layer, at single wavelengths, with the floor at the celerity of the stress of each flow (lines of the same colour; table~\ref{tab:bl} gives it averaged over the bands); dotted, the wavelength at which the depth of the kernel is half the thickness of the layer. Black, the turbulent channel and its kernel.}
\label{fig:blglob}
\end{figure}

In the boundary layer the kernel, built from the mean profile of each window with sources inside the layer, predicts the celerity of the three coarsest bands within two per cent (figure~\ref{fig:blglob}, table~\ref{tab:bl}). The slope follows the kernel as well. At $\Ret = 367$ the kernel of the coarsest band reaches about half the thickness of the layer, where the sources end, and the slope falls: with the constant of the turbulent channel the estimate is $0.90$ of the friction velocity. The kernel predicts the fall: with the profile and the thickness of the layer it gives $\kappa_p = 0.480$, and with that constant the estimate is $1.02$. At $\Ret = 446$ the slope over the three bands gives $1.04$ with the constant of the channel, but as the mean of a steeper and a shallower pair, $2.81$ and $2.04$ against $2.43$ and $2.44$ on the channel. The ratio of the two pair slopes is $0.71$--$0.73$ in both windows; with the sources ending at the edge, the kernel lowers it by $0.13$--$0.14$, about half of the measured drop. The slope estimator thus works while the depth of its coarsest kernel is a small fraction of the thickness of the layer: a fifth on the channel, against half in the boundary layer at $\Ret = 367$.

A second turbulent channel tests the constant: the channel of \citet{lozano2014time}, at $\Ret \approx 930$, from another code and in a smaller box. That database stores no pressure; we computed the wall pressure from its velocity fields with a Poisson solver, a reconstruction that remains a limitation of this test. The record gives twelve samples, six blocks in time on each of the two walls. The tracker returns $0.99 \pm 0.03$ of the friction velocity and the space--time correlation $0.96 \pm 0.02$, with the standard error over the samples, four per cent below their values on the first channel, $1.035$ and $1.000$. The two finer bands agree with the first channel within half a per cent, and the coarsest lies one per cent low. Over the two channels, with the tracker and the correlation, the friction velocity is returned within four per cent.

The slope estimator is thus global. It needs only images of the pressure, in pairs: the tracker takes the celerity of every feature from two frames close in time, $\delta t^+ \lesssim 5$ (\S\ref{sec:levelslope}). The error comes from the large structures, so the pairs must be far apart in time, to sample different ones (\S\ref{sec:local}); a time-resolved or long record is not needed.
\begin{table}
{\footnotesize\setlength{\tabcolsep}{5pt}
\begin{center}
\begin{tabular}{lcccccc}
\hline
& \multicolumn{3}{c}{$\Ret = 367$} & \multicolumn{3}{c}{$\Ret = 446$} \\
band & $\lameff^+$ & $C_p$ & kernel & $\lameff^+$ & $C_p$ & kernel \\
\hline
4 & 331  & 13.23 & 13.45 & 317  & 13.45 & 13.57 \\
5 & 643  & 14.86 & 14.98 & 624  & 15.35 & 15.24 \\
6 & 1189 & 15.93 & 16.11 & 1158 & 16.61 & 16.57 \\
\hline
\end{tabular}
\end{center}}
\caption{The pressure of the transitional boundary layer on its three coarsest bands, in two windows: effective wavelength, measured celerity in the local friction velocity, and the celerity predicted by the kernel with the mean profile of the layer and sources inside it, $y < \delta_{99}$, floor the celerity of the stress of each window, $C_u = 9.92$ and $10.10$, averaged over each band with the weight of the measurement.}
\label{tab:bl}
\end{table}
\begin{figure}
\centering
\includegraphics[width=.9\textwidth]{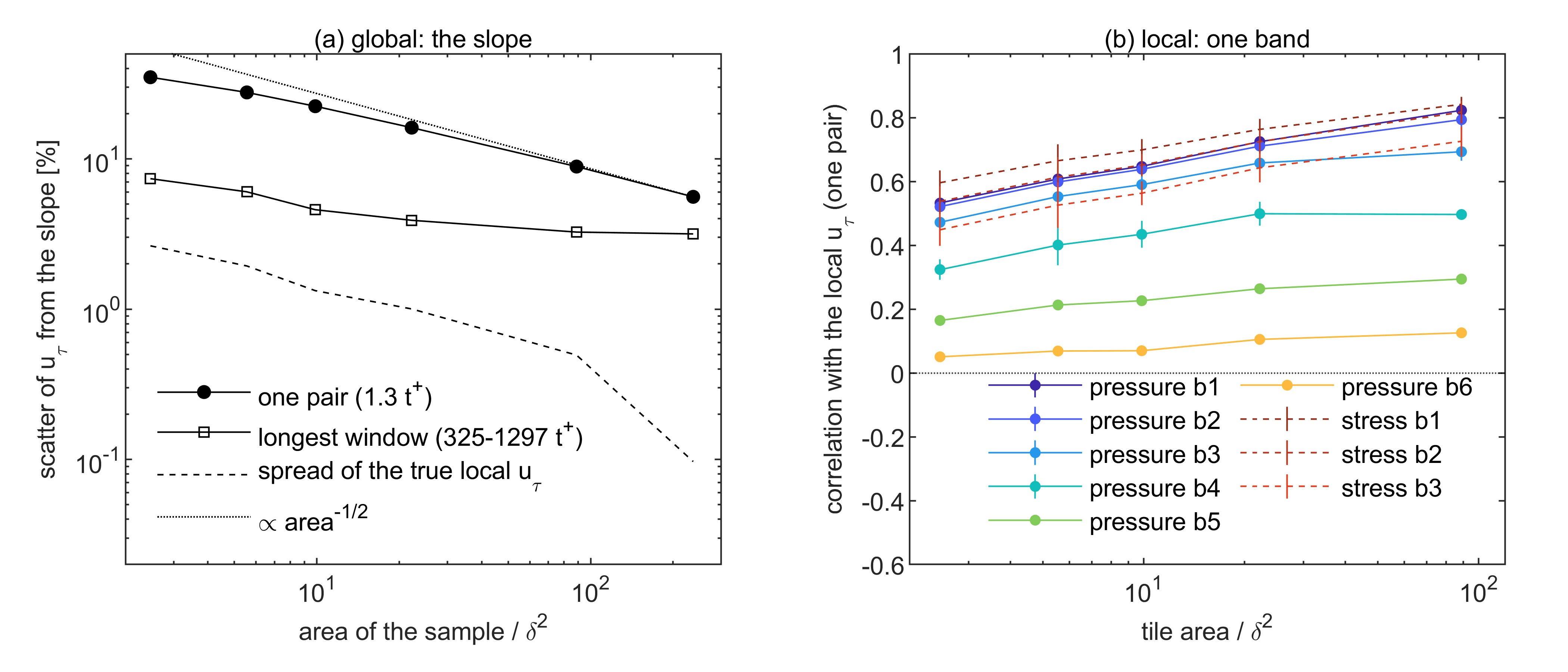}
\caption{Global and local. (a) The friction velocity from the slope over the three coarsest bands, on separate samples of the long dataset: scatter of the estimate about its mean over the samples, relative to the true value, against the area of the sample (the mean lies three to four and a half per cent high, the difference between the tracker and the kernel of \S\ref{sec:levelslope}), for one pair of frames and for the longest window each tile allows; dashed, the spread of the true local friction velocity over the same samples; dotted, the inverse square root of the area. (b) The correlation, over tiles and frames, between the true local friction velocity and the celerity of one band divided by its median over the dataset, from one pair of frames, against the area of the tile: the six bands of the pressure (solid) and the three finest of the stress (dashed). Mean over the positions of the grid of tiles; bars, the standard deviation between grids, on the first four bands of the pressure and on the stress.}
\label{fig:convergence}
\end{figure}

\subsection{Global and local estimates}\label{sec:local}\label{sec:localread}\label{sec:blx}
The slope estimator is a property of the ensemble. Computed on separate samples of the field, its scatter decreases as the inverse square root of the area (figure~\ref{fig:convergence}a): on the whole field it is five and a half per cent from one pair of frames, and three per cent over $160\,t^+$. The scatter comes from the large structures that carry the coarse bands, which differ from one sample to the next and live longer than the window. Strip by strip along the boundary layer, over four to ten thicknesses, the slope does not follow the decrease of the friction velocity.

A local estimate needs the celerity of single fine bands instead, whose coefficient holds on a patch of the wall. Tile by tile, the celerity of each band, divided by its median over the dataset, follows the true local friction velocity (figure~\ref{fig:convergence}b). From a single pair of frames, the first three bands of the pressure correlate with it at $0.7$ to $0.8$ on tiles of $9.4$ half-heights, at $0.7$ on tiles of $4.7$, and at $0.47$--$0.53$ on tiles of $1.6$; the stress gives the same, hardly better. The fourth band follows it less, and the two coarsest do not. The fine bands are tied to the near-wall cycle beneath them, the coarse bands of the pressure to motions that span the layer. On the larger tiles the correlation moves by about $0.1$ with the position of the grid, because the friction velocity has a spanwise pattern that persists in time.

\begin{figure}
\centering
\includegraphics[width=0.7\textwidth]{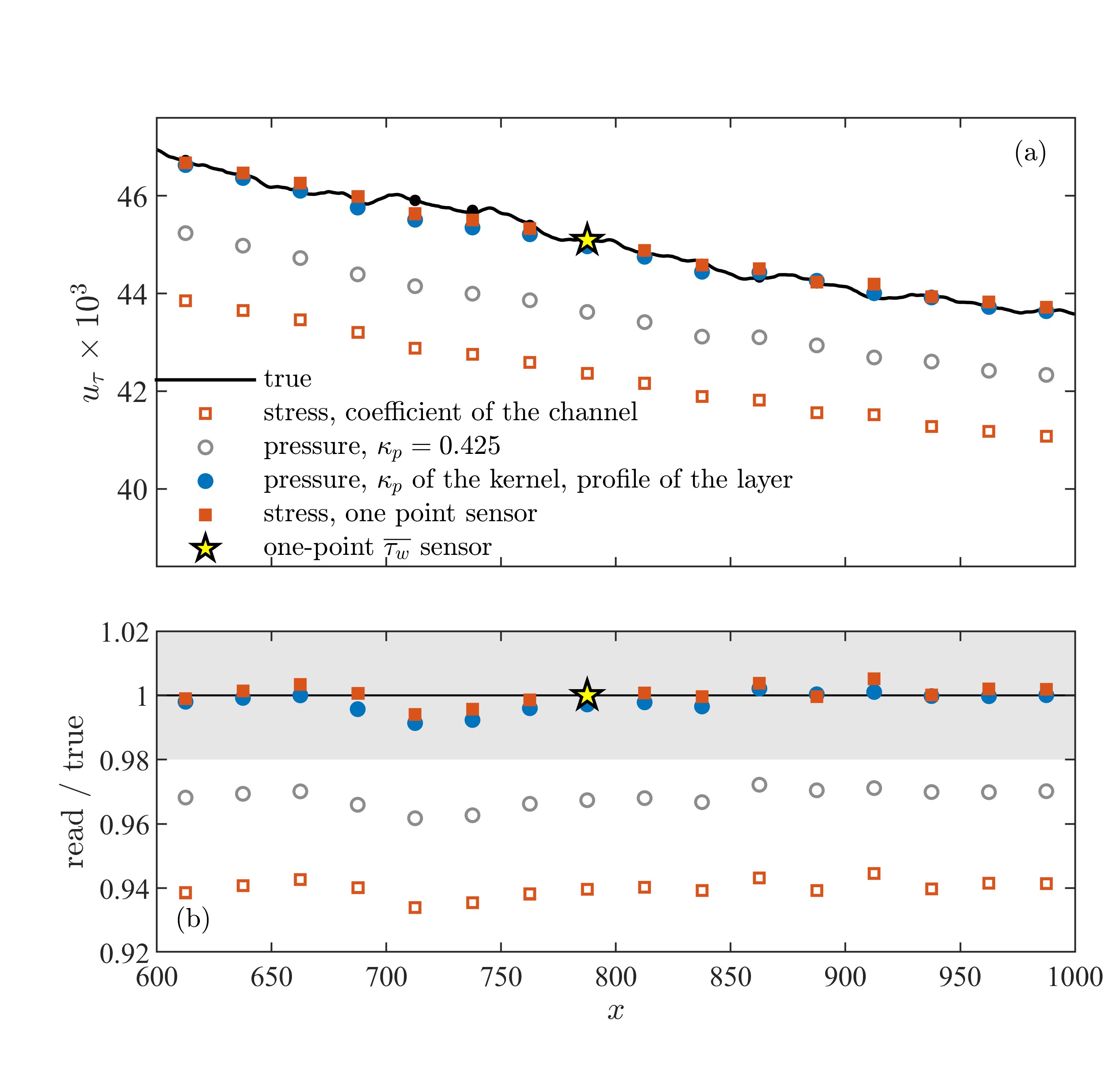}
\caption{The friction velocity along a flow that evolves: the transitional boundary layer, $x = 600$--$1000$ (top axis, $Re_\theta$ at five stations). (a) The true friction velocity (line, column by column; dots, per strip) and its estimate on sixteen strips from the celerity of the bands b1--b3, each band divided by one coefficient, set in four ways: the stress, with the coefficient of the turbulent channel (open squares); the pressure, with its global slope and the $\kappa_p$ of the turbulent channel, $0.425$ (open circles), or $\kappa_p = 0.438$ from the kernel with the profile of the layer at $x = 800$ (filled circles); the stress, with the coefficient fixed by a virtual sensor of the friction velocity at $x = 787.5L$, which returns its true mean value (filled squares; the star marks the sensor). (b) The ratio of each estimate to the true value; shaded, $\pm 2\%$.}
\label{fig:blx}
\end{figure}

A flow that evolves is the harder test. In the boundary layer the friction velocity falls by seven and a half per cent along the window, $x = 600$--$1000$. On sixteen strips, two to three thicknesses long, the celerity of the bands b1--b3 of both footprints, each band divided by one coefficient, follows the decrease within half a per cent (figure~\ref{fig:blx}): \eqref{eq:closure} holds along the layer with one coefficient for each band. Only the level depends on the coefficient, and it differs from that of the channel. In the boundary layer, at $\Ret \approx 320$--$490$, the coefficient of the stress is lower, as the near-wall profile is: by one to seven per cent on b2--b5 and by nine to ten per cent on b1. With the coefficient of the turbulent channel the stress is $6\%$ low. With the slope of the pressure over the whole window, the level is $3\%$ low with the $\kappa_p$ of the channel and within a quarter of a per cent with $\kappa_p = 0.438$ from the profile of the layer at $x = 800$. A virtual sensor of the friction velocity at one point brings the stress within $0.6\%$ everywhere. The fine bands follow the mean decrease, not its fluctuations in time.

The pressure does not give a more accurate level than the stress, but it gives one that needs no external coefficient. The coefficient of the stress footprint is a property of the stress pattern; that of a thermal footprint depends on the tracer and on the wall condition \citep{hetsroni2004,miozzi2026part2}. The slope of the pressure celerity, measured on the same wall, could set that coefficient in place, over the whole field; along the boundary layer it sets the level within three per cent.

\section{Discussion}\label{sec:discussion}
This section discusses in what sense the celerity is an observable of the flow, what the two footprints provide together, how far the results extend to experiments, pressure gradients and separated flows, and the limits of the approach; \citet{miozzi2026part2} applies it to a separated flow. \S\S\ref{sec:variable} and \ref{sec:heightscale} report on the results of the paper; \S\ref{sec:psp} is an outlook and \S\ref{sec:offset} a hypothesis, neither tested here.

\subsection{In what sense the celerity is an observable of the flow}\label{sec:variable}
A band-passed celerity could be only a convenient description of the footprint. We call it an observable of the flow if it meets three conditions: it does not depend on the method of measurement or on the decomposition; it is constrained and reproduced by a kinematic model rooted in the Poisson equation and the mean profile; and it returns a quantity of the flow that was not used to build it. This does not make it a state variable: no closed equation for the celerity is derived here. 

Four results meet these conditions: the first two for both footprints, the last two for the coarse bands of the pressure, the only footprint with a kernel; two more results, after the list, support them.
\begin{itemize}
	\item It does not depend on the method of measurement: two trackers that hold different quantities constant agree within one per cent; the weak form of Taylor's hypothesis, on the stress, lies within three per cent of them on the three middle bands and within seven on the other two \citep{miozzi2026part3}; and the space--time correlation at short lags, on the pressure, within two per cent on the four coarsest bands (\S\ref{sec:bands}; \citealp{miozzi2026part3}). 
	\item It does not depend on the decomposition: a celerity imposed on frames of the turbulent channel is recovered band by band. 
	\item It is reproduced by a kinematic model built on the kernel of the Poisson equation and the mean profile, with no adjustable constant once the celerity of the stress is supplied: these give the celerity of the coarse pressure bands in two channels within the uncertainty of the model, two to three per cent (\S\ref{sec:kernel}, table~\ref{tab:kernelmodels}). Its two assumptions were chosen by comparison with the measured celerity (\S\ref{sec:kernel}). 
	\item It carries a law of the flow: it grows with the logarithm of the scale at the rate that the kernel predicts from the inner profile, and returns the friction velocity of the channel within the three and a half per cent that separate the tracker and the correlation (\S\ref{sec:levelslope}). 
\end{itemize}
In support, it joins two footprints through one convection field: the model of the pressure needs, as the speed of its sources near the wall, the speed at which the stress pattern moves; without it the model falls short by up to six and a half per cent. And it marks events of the flow: the zero of each band lies upstream of the reattachment, in the order of the scales \citep{miozzi2026part2}. Nor is the celerity a proxy for the stress beneath it: the local stress explains two to seven per cent of the variance of the celerity of a feature (\S\ref{sec:offset}), so the celerity carries information that the stress does not.

This conclusion has three limits. It holds for the mean celerity of a band on the coarse bands of the pressure; on the fine bands the model follows the energetic patterns and the median over features does not. The local celerity is not shown to be a property of the flow above: the kernel gives the mean celerity, not its fluctuation (\S\ref{sec:offset}). And the thermal footprint has no kernel yet, so its celerity rests on the first two results only.

\subsection{The two footprints working together} \label{sec:hierarchy}\label{sec:joint}\label{sec:heightscale}
The height law \eqref{eq:heightlaw} turns each scale of the pressure into a height; it needs both footprints, each giving one part of it. For the pressure, the kernel and the mean profile give this height, but the constant of that law, and of the slope \eqref{eq:kappap}, depends on the floor of the convection velocity (\S\ref{sec:utau}). The celerity of the pressure alone does not fix that floor: any floor from $9$ to $11.5$ friction velocities, with a strength of the sources adjusted to it, reproduces the coarse bands within one per cent (appendix~\ref{app:assumptions}). The celerity of the stress measures that floor, the speed of the near-wall cycle, but the stress has no kernel and its scale carries no information on height.

Combined, they determine the map from wall data, under the assumption of the inner profile of a smooth wall in canonical conditions. The celerity of the stress gives the floor (\S\ref{sec:kernel}, table~\ref{tab:kernelmodels}), and with it $\kappa_p$ within two to three per cent. The slope of the pressure celerity then gives the friction velocity, and the inner profile gives the mean velocity, which predicts the celerity of the coarse pressure bands within two per cent (\S\ref{sec:utau}). The kernel finally assigns an equivalent height to each band of the pressure, within its self-similar range. This sequence has been verified here on the turbulent channel only. In the boundary layer the first link holds: the kernel model with the profile of the layer reproduces the coarse bands within two per cent, and the slope follows the kernel (\S\ref{sec:reach}). The level that the slope gives along the layer is three per cent low with the constant of the channel (\S\ref{sec:localread}). There, moreover, the profile was measured rather than rebuilt from the friction velocity, and no planes are available to check the heights.

\subsection{Pressure gradients, separated flows and joint wall measurements}\label{sec:psp}
The needs of an experiment follow from the tests above. The friction velocity of \eqref{eq:kappap} uses only the motion of the pressure pattern, not the gain of the paint, on which the amplitude depends; its sensitivity to the errors of a real paint, such as noise, illumination drift and a finite pixel, can be assessed only on measured images. The design follows from \S\S\ref{sec:reach} and \ref{sec:localread}: many pairs of images, close in time, $\delta t^+ \lesssim 5$, and far apart, for the global estimate; and the fine bands resolved, with a pixel well below a hundred viscous lengths, for the local estimate. A paint paired with a thermal footprint \citep{miozzi2020,miozzi2024}, or with another footprint of the stress, on one model, would give both halves of \S\ref{sec:heightscale}: the slope from the pressure, the floor from the other footprint, and two local estimates. The slope of the pressure would also calibrate the coefficient of the thermal footprint in place, over the whole field, replacing the point sensor it needs (\S\ref{sec:blx}).

All the results of this paper were measured in canonical flows: a channel and a boundary layer at zero pressure gradient. The kernel follows from the Poisson equation and holds for any mean flow. The model built on it does not: the speed of the sources, the floor, the coherent sum and the inner profile come from canonical flows. Its extension to a pressure gradient is therefore a testable step, not a result. The height law and $\kappa_p$ rest on the inner profile of a smooth canonical wall over the depth of the kernel, and on a near-wall floor of about ten friction velocities; a logarithmic layer is not needed as such, as \eqref{eq:identity} shows. Under a mild adverse or favourable gradient they may hold with the mean profile of the flow in the kernel, as they do in the boundary layer, but $\kappa_p$ then comes from that profile, which must be known. Under a strong gradient these assumptions no longer hold.

Under a pressure gradient the inner profile, and with it $\kappa_p$, depends on the parameter $p^+ = \nu\,\mathrm{d}P/\mathrm{d}x/(\rho\utau^3)$. A paint that measures the mean pressure gives $\mathrm{d}P/\mathrm{d}x$, so that $\kappa_p$ could be taken from a family of inner profiles with a pressure gradient and the estimate iterated on $p^+$; this is untested, and so is the model of the sources under a gradient. 

The stress footprint adds a constraint that needs no coefficient. Its celerity is $C_u\utau$: if the coefficient changes, with the gradient, the tracer or the coating, the level of the celerity changes, but its zeros do not move. Where the wall stress reverses, the zeros of the celerity locate the reversal without calibration and give the sign of the friction velocity on either side \citep{miozzi2026part2}; near them, a wrong coefficient gives an error that vanishes with the friction velocity. The pressure slope gives the level where the inner profile is known; the zeros of the stress anchor the friction velocity where it is not.

In separated flows the height law and the estimate of the friction velocity no longer apply, while the kernel still does. We expect, but have not tested, that under a separation bubble the two footprints part. The thermal footprint sees only the recirculation: a scale leaves it only if its layer reaches the wall, so its depth is bounded by the bubble \citep{miozzi2026part2}. The pressure has no such bound: through the kernel, its coarse bands should follow the detached shear layer above the bubble, and only its fine bands the recirculation. The scale at which the two celerities diverge would then indicate the height of the shear layer. Where the flow is needed in a layer above the wall, as in the material criteria of separation \citep{serra2018exact}, a band measured on the surface could provide it at the height of the motion that carries the band. 
\subsection{A hypothesis linking the fluctuation of the stress celerity and the modulation}\label{sec:offset}
The results above concern the mean celerity of a band. The celerity of each feature of the stress fluctuates about that mean, and two observations on the channel suggest what the fluctuation could carry; neither is developed here. First, it is only weakly tied to the stress beneath the feature. Against a permutation null, in which the stresses are shuffled among the features of each instant \citep{fisher1935}, the local stress explains two to seven per cent of its variance: the coupling is significant, at thirty to eighty standard errors, but far from the point-by-point tie of a quasi-steady response \citep{zhang2016qsqh}. Second, it follows the velocity directly above the feature. On the fourteen planes the stress correlates best with the velocity downstream, along the inclination of about $14^\circ$ of the wall-attached motions \citep{marusic2007}. The celerity of a band correlates best at zero streamwise separation, at a height that rises with the scale from the top of the buffer layer into the logarithmic region, where the mean flow is $1.5$ to $1.8$ times faster than the footprint. The motion at that height does not carry the pattern; it may modulate its speed.

\citet{renard2015} explain the fast convection of near-wall scales either by a core higher in the layer or by the modulation from the large scales. The celerity of the stress may separate the two: its mean is the speed of the near-wall cycle, and its fluctuation follows the larger motions above. These are correlations, which do not exclude a common forcing of the celerity and of the velocity above, or a bias of the tracker. If the hypothesis holds, the modulation of the near-wall cycle, which \citet{mathis2009} and \citet{bernardini2011} measure with the velocity at two heights, could be read from wall images alone. The test is to compare the two, scale by scale, at a higher Reynolds number, where the modulation is stronger (\S\ref{sec:limits}).

\subsection{Limits}\label{sec:limits}
The simulations calibrate and test the method: their footprints are the stress and the pressure themselves, free of noise, and the flow above the wall is available for comparison. They do not replace an experiment: a real footprint is a filtered image of them, a thermal footprint of the stress and a paint of the pressure, and an acquisition chain has errors that the simulations do not contain. The method carries over to another footprint, since it needs only pairs of images, close in time, of a scalar convected at the wall. The coefficient of the stress footprint does not, because it belongs to the tracer and the wall condition; the Prandtl-number factor of that
condition predicts it \citep{hetsroni2004,miozzi2026part2}, and a point measurement calibrates it. The slope of the pressure needs no coefficient, only $\kappa_p$.
With no kernel, the celerity of a thermal footprint rests only on the first two results of \S\ref{sec:variable}, the independence of the method of measurement and of the decomposition.

Three limits apply.
\begin{itemize}
	\item \emph{The resolved range of scales.} The finest band lies at the edge of the resolved range, since the channel of \S\ref{sec:channel} does not resolve the scales below $\lambda_x^+ \approx 50$; no result of the paper rests on that band alone. At the other end, a band needs about two wavelengths inside the field to be filtered, and the window of the tracker, $1.3\lambda$ wide, has to fit in it. On the field of the channel, about $9400\,\lp$ across the span, the coarsest band that can be read has $\lambda_x^+ \approx 4700$. The accuracy degrades before this limit. The number of wavelengths in the field falls as the square of the scale, from about $10^5$ on b1 to about $100$ on b6 and $24$ on b7. The spread of single features grows: the interquartile range is $17$--$20$ per cent of the median on b1--b5 and $24$ per cent on b6. A window smaller than the wavelength keeps the median within a few per cent, but not the single features (appendix~\ref{app:weighting}). For this reason, on the stress, b6 and b7 enter only figure~\ref{fig:cmap}(b).
	\item \emph{The coefficient between flows.} Between the two flows
the coefficient differs by up to seven per cent on b2--b5 and by about ten per cent on b1, which bounds how far its value carries between flows
with the same tracer; one point measurement of the friction velocity removes that difference along a developing
layer (\S\ref{sec:blx}).
	\item \emph{The largest scales of the pressure.} At $\Ret = 5200$ the kernel model puts their celerity at $21\,\utau$, while in boundary layers at the same Reynolds number the largest scales of the wall pressure convect at about $0.75$ of the free stream \citep{deshpande2025pressure}, about $22\,\utau$. The two values are close, but one comes from a model and the other from an outer scaling; time-resolved wall data at higher Reynolds numbers would test both.
\end{itemize}

The combined use of the two footprints has limits of its own. The height law holds only where the sources are self-similar, and the coherent sources it assumes are chosen by the celerity: the planes support their speeds, not their weights (\S\ref{sec:kernel}). Both the height law and the logarithmic law rest on three bands, b4--b6, over a factor of four in wavelength. With the present data a scaling law and a local trend over this range cannot be told apart. The free exponent of the height law, $1.01 \pm 0.03$ over the blocks (appendix~\ref{app:assumptions}), and the agreement of the slope with the constant that the kernel computes from the inner profile are consistent with a scaling law, but do not prove it. The floor holds for the near-wall cycle of a smooth wall; on a rough wall or under a strong gradient it has to be measured, which the second footprint provides.

Two further tests are needed. A second Reynolds number would test the kernel model on coarser bands, where it places five bands in the logarithmic layer instead of two, and so whether the two laws extend beyond three bands; it would also test whether the fluctuation of the stress celerity reads the modulation, which is stronger there.

\section{Conclusions}\label{sec:conclusions}
This paper measures the celerity of two wall footprints, the stress and the pressure, the speed of their patterns scale by scale and from the wall alone, and asks whether it is an observable of the flow, in the sense of \S\ref{sec:variable}. In different simulations the flow above the wall is known, so each result was compared with it, on a turbulent channel at $\Ret = 1000$, with planes above the wall, and on a developing boundary layer.

The two footprints of the same flow behave differently. The pattern of the stress convects with the near-wall cycle, at about ten friction velocities over the resolved scales, $\lameff^+ \approx 60$--$700$; its celerity is nearly constant on the middle bands, within one per cent of $10.3$, and departs from it only at the two ends, three per cent lower on the finest band and three and a half per cent higher on the coarsest. The celerity of the pressure grows with the scale, from $12$ to $17$ friction velocities. The two trackers agree within one per cent on every band of both footprints.

On the three coarsest bands the celerity of the pressure is the mean velocity at about $0.6\,\lameff/2\pi$, a fixed fraction of the depth of the Poisson kernel. The kernel model reproduces these bands in two channels from different codes, within its uncertainty of two to three per cent. In the model, sources of uniform strength add coherently through the kernel and move near the wall at the measured celerity of the stress. With that celerity supplied, the model has no adjustable constant. Its two assumptions were chosen by comparison with the data; the celerity constrains them but does not identify them uniquely. The two footprints are thus related through one convection field.

The pressure celerity carries a law of the flow, and the law gives the friction velocity. Its growth with the logarithm of the scale follows the overlap law postulated by \citet{panton1974}, with a constant $\kappa_p \approx 0.43$ that the kernel computes from the inner profile and the floor, set by the celerity of the stress. Inverted, it is the slope estimator of $\utau$, a Clauser fit with the wavelength in place of the distance from the wall: it returns the friction velocity without the amplitude of the pressure: within the three and a half per cent that separate the tracker and the correlation on the channel, and within four per cent on a second channel that played no part in building the constant. 

The slope estimator is global, a property of the ensemble of patterns. It holds while the depth of the kernels stays well below the thickness of the layer: at the lowest Reynolds number of the boundary layer the coarsest kernel reaches half of it, and the estimate falls by ten per cent, as the kernel predicts from the profile of the layer. Locally, on tiles of a few half-heights, the fine bands of both footprints follow the friction velocity instead, with one coefficient for each band, also along a developing boundary layer; there the slope of the pressure sets their level within three per cent, and could calibrate in place the coefficient of any other footprint on the same wall. Under a pressure gradient the coefficient may change, but the zeros of the stress celerity, which no coefficient can move, still locate the reversal of the wall stress.

Within these tests, the celerity is therefore a reproducible observable of the flow, in the sense of \S\ref{sec:variable}, and a wall image can measure the friction velocity from it.

The method requires pairs of images, close in time, of a scalar convected at the wall. The next steps follow from its assumptions. All the measurements are at $\Ret \le 1000$, and time-resolved wall data at higher Reynolds numbers would test the coarser bands that the kernel adds to the same law, and the largest scales of the pressure remain open. The kernel assumes nothing about the mean flow, but the kernel model takes its sources, floor and inner profile from canonical flows (\S\ref{sec:limits}); pressure gradients and rough walls test these, and there the floor must be measured. The fluctuation of the stress celerity, weakly tied to the local stress and aligned with the velocity directly above, is a candidate wall measure of the modulation of the near-wall cycle. Separation is the most demanding case: the stress vanishes and the map from scale to height is not known \citep{miozzi2026part2}.

\section*{Statements}

\paragraph{Acknowledgements.}
	MM gratefully acknowledges Dr. Christian Klein, Dr. Marco Costantini and the Dept. of Experimental Methods of the DLR Institute of Aerodynamics and Flow Technology for the meaningful discussions and continuous support developed in these years of fruitful collaboration.

	MM also gratefully acknowledges the Johns Hopkins Turbulence Database (JHTDB) for providing open access to their Direct Numerical Simulation datasets of the Turbulent Channel Flow at $\Ret=1000$ \citep{graham2016web} and $\Ret=5200$ \citep{lee2015direct}, and of the Transitional Boundary Layer \citep{zaki2013}, and the Universidad Polit\'ecnica de Madrid for open access to the time-resolved turbulent channel at $\Ret \approx 930$ \citep{lozano2014time}.

	During the preparation of this manuscript, the author used Anthropic Claude to assist with the pressure extraction from data of Universidad Polit\'ecnica de Madrid, the preparation of analysis scripts and language editing. The scientific objectives, methodological choices, validation criteria, interpretation of the results and conclusions were determined and verified by the author. All AI-assisted code, analyses and text were critically reviewed and, where necessary, modified by the author, who takes full responsibility for the content of the manuscript.

\paragraph{Funding.}
This research received no specific grant from any funding agency in the public, commercial, or not-for-profit sectors. It was a curiosity-driven study conducted using institutional internal resources from CNR-INM. 

\paragraph{Declaration of interests.}
The author reports no conflict of interest.

\paragraph{Data availability statement.}
The datasets are openly available at the Johns Hopkins Turbulence Databases and at the database of the Universidad Polit\'ecnica de Madrid:
\begin{itemize}
	\item[--]  Turbulent Channel Flow, $\Ret=1000$: \url{https://doi.org/10.7281/T10K26QW}.
	\item[--]  Turbulent Channel Flow, $\Ret=5200$: 	\url{https://doi.org/10.7281/T1PV6HJV}.
	\item[--]  Transitional Boundary Layer: \url{https://doi.org/10.7281/T17S7KX8}.
	\item[--]  Turbulent Channel Flow, $\Ret \approx 930$, time-resolved \citep{lozano2014time}: \url{http://hal.dmt.upm.es/raw_database/Channels/Re950/2pipi/}.
\end{itemize} 
The tracking outputs developed in this work, and the wall pressure computed for the second turbulent channel, are available from the author on reasonable request.

\paragraph{Supplementary data.}
	Supplementary movies are available as ancillary files of this arXiv record (Movie1.mp4, Movie2.mp4).
	
	Movie~1: Tracking of the stress footprint of the JHTDB turbulent channel at $\Ret = 1000$ \citep{graham2016web}, in the frame of the simulation grid. Left: Evolution in time of the stress fluctuations. Right: Tracking of the stress fluctuations. Trajectories have a comet of $31$ viscous time units, and are coloured by a diverging colour map. Colours reporting the signed spanwise celerity of the stress fluctuations emphasize the coherent structures evolution and the tracker's capability in resolving small displacements.
	
	Movie~2: Tracking of the pressure footprint of the JHTDB turbulent channel at $\Ret = 1000$ \citep{graham2016web}, in the frame of the simulation grid. Left: Evolution in time of the pressure fluctuations. Right: Tracking of the pressure fluctuations. Trajectories have a comet of $31$ viscous time units, and are coloured by a diverging colour map. Colours reporting the signed spanwise celerity of the pressure fluctuations emphasize the coherent structures evolution and the tracker's capability in resolving small displacements.

\appendix

\section{The slope of the kernel model}\label{app:identity}\label{sec:identity}
Start from the kernel model \eqref{eq:kernelmodel}, with $k = |k|$ and the weight of the kernel normalised. Since $\mathrm{d}\ln\lambda = -\mathrm{d}\ln k$ and $(ky - 1)\,k\,\mathrm{e}^{-ky} = -\,\mathrm{d}(y\,k\,\mathrm{e}^{-ky})/\mathrm{d}y$,
\begin{equation}
  \tilde g = -k\,\frac{\mathrm{d}\tilde C_p}{\mathrm{d}k} = \int_0^\infty U_s^+\, (ky - 1)\, k\,\mathrm{e}^{-ky}\, \mathrm{d}y
    = \int_0^\infty y\,\frac{\mathrm{d}U_s^+}{\mathrm{d}y}\, k\,\mathrm{e}^{-ky}\, \mathrm{d}y ,
\end{equation}
the boundary terms vanishing because $U_s$ is finite at the wall and the weight decays. This is \eqref{eq:identity}. On a turbulent channel the integral stops at the centreline and the weight is normalised over that depth; the slope is then $k$ times the covariance of $y$ and $U_s$ under the weight, which reduces to \eqref{eq:identity} while the kernel does not reach the centreline. On both profiles and on the three coarsest bands, the truncated form agrees with finite differences of the model within $10^{-4}$, for $\tilde g = 2.29$--$2.48$; the infinite form agrees as well while the kernel does not reach the centreline, and departs from them where it does, by ten per cent at $\lambda^+ = 1358$ for $\Ret = 1000$.

On a profile that is logarithmic at every height, $U^+ = \kappa^{-1}\ln y^+ + B$, \eqref{eq:kernelmodel} can be integrated. Since $\int_0^\infty \ln y\,|k|\,\mathrm{e}^{-|k|y}\,\mathrm{d}y = -\ln|k| - \gamma$, with $\gamma$ the Euler constant, $\tilde C_p = U^+(\mathrm{e}^{-\gamma}/|k|)$ and $a = \mathrm{e}^{-\gamma}$.

If the profile is logarithmic above the floor height $y_f$, where $U(y_f) = U_{s0}$, then $\Xi_s = 1/\kappa$ above $y_f$ and zero below, and
\begin{equation}
  \tilde g = \frac{1}{\kappa}\,\mathrm{e}^{-k y_f}, \qquad y_f^+ = \mathrm{e}^{\kappa (U_{s0}^+ - B)} .
\end{equation}
The floor removes a fraction $1 - \mathrm{e}^{-ky_f}$ of the slope, larger on the finer bands. With $\kappa = 0.41$ and $B = 5.2$ the floor height is $7.2$; with $\kappa = 0.384$ and $B = 4.17$ it is $9.4$. These are heights of logarithmic laws extrapolated into the buffer layer; on the real profile $U^+ = 10$ lies at $y^+ = 13$. A smaller $\kappa$ comes with a smaller $B$, hence a higher floor, and loses more of its slope to it. This is why the slope hardly changes with the profile: built with $\kappa = 0.41$ or $0.384$, the kernel predicts it within a few tenths of a per cent, although the celerity itself moves by three per cent. The real profile adds the buffer layer, where $\Xi_s$ exceeds $1/\kappa$, and the dip near $y^+ = 70$, where it falls below; both are inner features, which is why $\kappa_p$ depends on $\lambda^+$ and not on $\Ret$ (figure~\ref{fig:constant}b). Table~\ref{tab:kappap} gives $\kappa_p$ for the mean profiles of \citet{lee2015direct}.

\begin{table}
{\footnotesize
\begin{center}
\begin{tabular}{lcccc}
\hline
$\lambda^+$ & 472 & 944 & 1888 & 3776 \\
\hline
$\Ret = 1000$ & 0.429 & 0.409 & -- & -- \\
$\Ret = 5200$ & 0.436 & 0.415 & 0.402 & 0.391 \\
\hline
\end{tabular}
\end{center}}
\caption{$\kappa_p = 1/\tilde g$ from \eqref{eq:identity} for the mean profiles of \citet{lee2015direct}, with the measured floor $10.32\,\utau$, at one wavelength; a dash where the kernel reaches the centreline. A floor one friction velocity lower or higher moves the values by $-6$ and $+8\%$ at $\lambda^+ = 472$, and by less at longer wavelengths. Averaged over the bands, the value on the three coarsest bands at $\Ret = 1000$ is $0.425$ (\S\ref{sec:levelslope}).}
\label{tab:kappap}
\end{table}

\section{Weighting of the measurement and assumptions of the model}\label{app:estimators}
This appendix collects the checks behind \S\ref{sec:carrier}: how the weighting of a measurement moves the celerity (\S\ref{app:weighting}), and how the assumptions of the kernel model move its prediction (\S\ref{app:assumptions}).

Table~\ref{tab:budget} collects the uncertainties of the celerity of the three coarsest pressure bands and of its slope. Those of the measurement are statistical or come from the choice of the tracker, the statistic or the frame interval; those of the model are structural, and move the model, not the data.

\begin{table}
{\footnotesize\setlength{\tabcolsep}{5pt}
\begin{center}
\begin{tabular}{>{\raggedright\arraybackslash}p{6.6cm}>{\centering\arraybackslash}p{3.1cm}>{\centering\arraybackslash}p{3.7cm}}
\hline
source & celerity, b4--b6 & slope \\
\hline
\multicolumn{3}{l}{\emph{measurement}} \\
sampling, eight blocks of $162\,t^+$ & $0.2$ (b4, b5), $0.7$ (b6) & $3$ over $160\,t^+$, $5.5$ from one pair \\
tracker formulation & $\le 1$ & $0.3$ \\
median over features or space--time correlation & $\le 2$ & $3$ \\
frame interval $\delta t^+ = 10.4$ instead of $\lesssim 5$ & -- & $-5.5$ \\
streamwise instead of radial wavelength & -- & $+10$ \\
\multicolumn{3}{l}{\emph{kernel model}} \\
floor $9$ or $11\,\utau$ instead of the stress celerity & $\le 2$ & $-4$, $+5$ ($\kappa_p$) \\
model read at $\lameff$ instead of averaged over the band & $-0.4$ to $-0.9$ & $+1.5$ \\
band weight $k_x^2|G_s|^2E$ instead of $|G_s|^2E$ & $-3$ & $0.2$ \\
measured convection velocity instead of the floor & $\le 2$ & -- \\
strength and correlation of the sources, $|m| \le 0.1$, $\ell|k| \ge 1.5$ & $\le 2.5$ (rms) & $\le 3$ ($\kappa_p$) \\
depth of the channel, normalisation to the centreline & $1$ (b6) & -- \\
viscous term of the wall condition & $< 0.15$ & -- \\
\hline
\end{tabular}
\end{center}}
\caption{Uncertainties of the celerity of the three coarsest pressure bands and of its slope over them, in per cent, on the turbulent channel. Measurement: the sampling is statistical, the other rows are choices of the tracker, the statistic, the frame interval or the wavelength. Kernel model: structural uncertainties, which move the model and not the measurement; together they set its uncertainty, two to three per cent. The residuals of table~\ref{tab:kernelmodels}, about one per cent, lie well inside it.}
\label{tab:budget}
\end{table}

\subsection{Weighting of the celerity}\label{app:weighting}
A convection velocity is an average, and its value depends on its weights. The trackers give each feature one vote; the space--time correlation and the $k_x$--$\omega$ spectrum weight each region, or each mode, by its energy. Where the energetic patterns travel at another speed than the weak ones, the two averages differ, whatever the method.

For the pressure, the peak of the space--time correlation at the frame interval of the trackers agrees with them within two per cent on the four coarsest bands, and lies ten and five per cent low on b1 and b2. There the energetic patterns are the slow ones: on b1 the correlation gives $10.6$ on the most energetic quarter of the field and $12.3$ on the least. With each band divided by its local root mean square, so that every region counts the same, the correlation meets the trackers within $0.3$ per cent on the three coarsest bands and within four on the three finest; on a synthetic pair with an imposed celerity for each wavelength, the two agree within one per cent on every band. On the long dataset (\S\ref{sec:levelslope}), weighted as the trackers, the $k_x$--$\omega$ median grows on the three coarsest bands by $g = 2.41$, returns $1.02$ of the friction velocity, and lies $4.5$--$6$ per cent above the trackers. The kernel model, a coherent sum, also weights the energetic patterns: on the finer bands it lies two to ten per cent below the trackers, and meets the energy-weighted celerity, $10.8$ against $10.9$ on b1.

For the stress, the spectrum needs the long record, $1000$ instants over $T^+ \approx 1300$; on $125$ instants a frequency bin is two to five friction velocities on b4 and b5. The weight it shares with the trackers (\S\ref{sec:coefficient}) follows from a least-squares step on a window: over a short interval the displacement is $\sum k_x\omega|\hat\theta|^2/\sum k_x^2|\hat\theta|^2$ over the modes of the window, and after the band filter $|\hat\theta|^2$ carries the factor $|G_s|^2$. The affine deformation of the window leaves the translation, and so the weight, unchanged to first order in the displacement. With this weight the spectrum gives $9.2$, $9.8$, $10.2$, $10.3$ and $10.9$ on b1 to b5, the same within $0.03$ friction velocities on halves and quarters of the record up to b4, and $0.13$ on b5. On b6 and b7 one frequency bin is nine and fifteen per cent of the celerity: the spectrum gives $13.4$ and $16.1$, its halves $12.9$ and $15.4$, and the tracker, $12.2$ on b6, lies within one bin.

The tracker reads b6 with a window of radius $84$ pixels. Capped at $32$ pixels, as in a correlation of particle images, the window leaves b1--b4 unchanged, moves b5 by $0.2$ per cent and lowers b6 by three per cent, to $11.8$; but the interquartile range on b6 widens from $10.8$--$13.8$ to $7.3$--$16.6$, and on b7, $0.4$--$30.9$, single celerities are no longer a measurement. A window much smaller than the wavelength carries the median motion of a band within a few per cent, but not the motion of each feature.

\subsection{Assumptions of the kernel model}\label{app:assumptions}
The Green function \eqref{eq:green} neglects the viscous term of the wall condition, a pressure set by the divergence of the wall stress, $\hat p_s = \mathrm{i}(k_x\hat\tau_x + k_z\hat\tau_z)/|k|$. On the turbulent channel it is six to seven per cent of the rms of the three coarsest bands and moves their correlation celerity by less than $0.15$ per cent; on the three finest bands, by $0.4$ to $1.1$ per cent.

On the turbulent channel the integral of \eqref{eq:kernelmodel} stops at the centreline and is normalised over that depth, $\tilde C_p = \int_0^h U_s^+ |k| \mathrm{e}^{-|k|y} \mathrm{d}y / (1 - \mathrm{e}^{-|k|h})$. The normalisation is one per cent on b6 and negligible on the finer bands; all the values of the model use this form.
\begin{table}
	{\footnotesize\setlength{\tabcolsep}{5pt}
		\begin{center}
			\begin{tabular}{lcccc}
				\hline
				sources & b4 & b5 & b6 & $\kappa_p$ \\
				\hline
				uniform, coherent \eqref{eq:kernelmodel} & $+0.3$ & $-0.1$ & $-0.3$ & $1$ \\
				strength $(|k|y)^{m}$, $m = -0.10$ & $-1.9$ & $-2.5$ & $-2.7$ & $1.029$ \\
				\phantom{strength $(|k|y)^{m}$,} $m = -0.05$ & $-0.8$ & $-1.3$ & $-1.5$ & $1.012$ \\
				\phantom{strength $(|k|y)^{m}$,} $m = +0.05$ & $+1.4$ & $+1.0$ & $+0.7$ & $0.990$ \\
				\phantom{strength $(|k|y)^{m}$,} $m = +0.10$ & $+2.4$ & $+2.1$ & $+1.7$ & $0.981$ \\
				correlated over $\ell$, $\ell|k| = 5$ & $-0.7$ & $-1.0$ & $-1.1$ & $0.995$ \\
				\phantom{correlated over $\ell$,} $\ell|k| = 1.5$ & $-2.4$ & $-2.6$ & $-2.4$ & $0.993$ \\
				\phantom{correlated over $\ell$,} $\ell|k| = 0.5$ & $-5.0$ & $-4.9$ & $-4.5$ & $0.995$ \\
				energy sum ($\ell \to 0$) & $-10.3$ & $-10.7$ & $-10.2$ & $1.070$ \\
				\hline
			\end{tabular}
	\end{center}}
	\caption{Sensitivity of the kernel model to the assumptions on the sources, on the turbulent channel: error of the predicted celerity of the three coarsest pressure bands in per cent of the measured one, and $\kappa_p$ relative to that of the uniform coherent model. Sources of strength $(|k|y)^m$ add coherently; sources of uniform strength correlated over a length $\ell$, with correlation $\mathrm{e}^{-|y-y'|/\ell}$, add partially. Floor $10.32\,\utau$, the measured celerity of the stress. The model is read at the effective wavelength of each band; averaged over the band, as in table~\ref{tab:kernelmodels}, every value rises by $0.4$ to $0.9$.}
	\label{tab:sources}
\end{table}

The floor, the band weight, the statistic and the sampling move the model as listed in table~\ref{tab:budget}; the band weight $k_x^2|G_s|^2E$ shortens the radial wavelength by ten to sixteen per cent. With the convection velocity measured in the flow at each height, on a vertical plane and on the planes above the wall, in place of $U_s$, the model reproduces the three coarsest bands within two per cent. Fitted with a free exponent over b4--b6, the height law gives $y_{a_p} \propto \lameff^{1.02}$ with the intensity tracker and $\lameff^{1.03}$ with the phase tracker, and $1.01 \pm 0.03$ over the blocks; these share the largest structures, so the spread is not a confidence interval.

Table~\ref{tab:sources} gives the sensitivity of the model to the strength and the correlation of the sources, with the floor at the measured celerity of the stress, $10.32\,\utau$. The celerity is the average of $U_s$ weighted by the share of each height in the variance of the wall pressure,
\[
A(y)\,\mathrm{e}^{-|k|y} \int_0^\infty A(y')\,\mathrm{e}^{-|k|y'} \rho(y, y')\, \mathrm{d}y',
\]
for sources of amplitude $A$ and correlation $\rho$: coherent sources, $\rho = 1$, give the weight of \eqref{eq:kernelmodel}, uncorrelated ones the energy sum, $A^2\mathrm{e}^{-2|k|y}$. The three coarsest bands stay within two and a half per cent in root mean square only for strengths $(|k|y)^m$ with $|m| \le 0.1$ and correlation lengths $\ell \ge 1.5/|k|$; over these models $\kappa_p$ changes by at most three per cent. With the floor also free, floor and strength trade off: any floor from $9$ to $11.5$ friction velocities reproduces the three coarsest bands within one per cent with $|m| \le 0.05$, while $\kappa_p$ moves from $0.39$ to $0.45$. The celerity of the pressure alone does not fix the floor; that of the stress does (\S\ref{sec:heightscale}).

The planes above the wall test both assumptions on the rapid part of the pressure, a sum of contributions from each height. Each contribution travels within a few per cent of $U_s$ at its height, the floor included. Summed with the uniform weights of the model, their speeds give the celerity of the whole pressure within one per cent on the three coarsest bands; summed with their own shares, they give the rapid part, three to seven per cent slower. The uniform weights therefore describe the whole pressure, not the shares of the rapid term. On b6 the rapid source, $2\,\mathrm{d}U/\mathrm{d}y\,\partial v/\partial x$, is uniform within ten per cent from $y^+ = 44$ to $250$, as expected where $v$ grows about as $y$ under an attached motion and $\mathrm{d}U/\mathrm{d}y$ falls as $1/y$; on b4 and b5 it falls with height, which is why the rapid part alone travels slower.

\bibliographystyle{abbrvnat}
\bibliography{refs}

@article{anantharamu2020,
  author  = {Anantharamu, S. and Mahesh, K.},
  title   = {Analysis of wall-pressure fluctuation sources from direct numerical simulation of turbulent channel flow},
  journal = {Journal of Fluid Mechanics},
  volume  = {898},
  pages   = {A17},
  year    = {2020},
  doi     = {10.1017/jfm.2020.412}
}

@article{baars2016,
	title = {Spectral stochastic estimation of high-Reynolds-number wall-bounded turbulence for a refined inner-outer interaction model},
	author = {Baars, Woutijn J. and Hutchins, Nicholas and Marusic, Ivan},
	journal = {Physical Review Fluids},
	volume = {1},
	issue = {5},
	pages = {054406},
	numpages = {23},
	year = {2016},
	month = {Sep},
	publisher = {American Physical Society},
	doi = {10.1103/PhysRevFluids.1.054406},
}

@article{baars2024, 
	title={Reynolds-number scaling of wall-pressure–velocity correlations in wall-bounded turbulence},
	volume={981}, 
	DOI={10.1017/jfm.2024.46}, 
	journal={Journal of Fluid Mechanics}, 
	author={Baars, Woutijn J. and Dacome, Giulio and Lee, Myoungkyu}, 
	year={2024}, 
	pages={A15}
	}

@article{bernardini2011,
  author  = {Bernardini, M. and Pirozzoli, S.},
  title   = {Inner/outer layer interactions in turbulent boundary layers: a
             refined measure for the large-scale amplitude modulation mechanism},
  journal = {Physics of Fluids},
  volume  = {23},
  number  = {6},
  pages   = {061701},
  year    = {2011},
  doi = {10.1063/1.3589345}
}

@article{costantini2021,
	AUTHOR = {Costantini, Marco and Henne, Ulrich and Klein, Christian and Miozzi, Massimo},
	TITLE = {Skin-Friction-Based Identification of the Critical Lines in a Transonic, High Reynolds Number Flow via Temperature-Sensitive Paint},
	JOURNAL = {Sensors},
	VOLUME = {21},
	YEAR = {2021},
	NUMBER = {15},
	ARTICLE-NUMBER = {5106},
	PubMedID = {34372345},
	ISSN = {1424-8220},
	DOI = {10.3390/s21155106}
}

@article{costantini2026ramp,
	title = {Study of ramp-induced turbulent boundary layer separation and reattachment via temperature-sensitive paint and Lagrangian particle tracking},
	journal = {Experimental Thermal and Fluid Science},
	volume = {179},
	pages = {111822},
	year = {2026},
	doi = {https://doi.org/10.1016/j.expthermflusci.2026.111822},
	author = {Marco Costantini and Christian Klein and Andrea {De Vincenzo} and Reinhard Geisler and Philipp Godbersen and Jonathan Lemarechal and Daniel Schanz and Andreas Schröder and Tobias Knopp and Cornelia Grabe and Stephan Sattler and Massimo Miozzi},
}

@article{cremades2026nearwall,
  author  = {Cremades, A. and Hoyas, S. and Vinuesa, R.},
  title   = {The near-wall cycle for skin-friction generation revealed through explainable deep learning},
  journal = {arXiv:2608.19213},
  year    = {2026},
  doi = {10.48550/arXiv.2608.19213}
}

@Article{         delalamo2009,
	author        = {Del \'{A}lamo,J. C. and Jim\'{e}nez,J.},
	year          = {2009},
	title         = {Estimation of turbulent convection velocities and
	corrections to {T}aylor's approximation},
	journal       = {Journal of Fluid Mechanics},
	volume        = {640},
	pages         = {5-26},
	doi = {10.1017/S0022112009991029}
}

@article{delalamo2004,
	author  = {Del \'{A}lamo, J. C. and Jim\'{e}nez, J. and Zandonade, P. and Moser, R. D.},
	title   = {Scaling of the energy spectra of turbulent channels},
	journal = {Journal of Fluid Mechanics},
	volume  = {500},
	pages   = {135--144},
	year    = {2004},
	doi     = {10.1017/S002211200300733X}
}

@article{dennis2008limitations,
  author  = {Dennis, D. J. C. and Nickels, T. B.},
  title   = {On the limitations of {T}aylor's hypothesis in constructing long structures in a turbulent boundary layer},
  journal = {J. Fluid Mech.},
  volume  = {614},
  pages   = {197--206},
  year    = {2008},
  doi = {10.1017/s0022112008003352}
}

@article{deshpande2025pressure,
	title = {Convection velocities and velocity coupling of outer-scaled wall-pressure fluctuations in canonical turbulent boundary layers},
	author = {Deshpande, Rahul and Hassanein, Abdelrahman and Baars, Woutijn J.},
	journal = {Physical Review Fluids},
	volume = {11},
	issue = {6},
	pages = {064612},
	numpages = {27},
	year = {2026},
	month = {Jun},
	publisher = {American Physical Society},
	doi = {10.1103/8gn7-k6nm},
}

@article{eckelmann1974,
	author    = {Eckelmann, Helmut},
	title     = {The structure of the viscous sublayer and the adjacent wall region in a turbulent channel flow},
	journal   = {Journal of Fluid Mechanics},
	year      = {1974},
	volume    = {65},
	number    = {3},
	pages     = {439--459},
	doi       = {10.1017/S0022112074001479},
	publisher = {Cambridge University Press}
}

@article{encinar2019logarithmic,
	author  = {Encinar, M. P. and Jim\'enez, J.},
	title   = {Logarithmic-layer turbulence: a view from the wall},
	journal = {Physical Review Fluids},
	volume  = {4},
	pages   = {114603},
	year    = {2019}
}

@book{fisher1935,
  author    = {Fisher, R. A.},
  title     = {The Design of Experiments},
  publisher = {Oliver and Boyd},
  address   = {Edinburgh},
  year      = {1935}
}

@article{foroozan2025instantaneous,
	title = {Resolving convective velocities of turbulent boundary layer-induced convective heat transfer fluctuations at the wall},
	author = {Foroozan, Firoozeh and Ianiro, Andrea and Discetti, Stefano and Baars, Woutijn J.},
	journal = {Physical Review Fluids},
	volume = {10},
	issue = {9},
	pages = {094904},
	numpages = {19},
	year = {2025},
	month = {Sep},
	publisher = {American Physical Society},
	doi = {10.1103/bs9l-bhqz},
}

@article{graham2016web,
  author  = {Graham, J. and Kanov, K. and Yang, X. I. A. and Lee, M. and
             Malaya, N. and Lalescu, C. C. and Burns, R. and Eyink, G. and
             Szalay, A. and Moser, R. D. and Meneveau, C.},
  title   = {A {W}eb services accessible database of turbulent channel flow and
             its use for testing a new integral wall model for {LES}},
  journal = {Journal of Turbulence},
  volume  = {17},
  number  = {2},
  pages   = {181--215},
  year    = {2016},
  doi = {10.1080/14685248.2015.1088656}
}

@article{guastoni2021convolutional,
	author  = {Guastoni, L. and G\"uemes, A. and Ianiro, A. and Discetti, S. and Schlatter, P. and Azizpour, H. and Vinuesa, R.},
	title   = {Convolutional-network models to predict wall-bounded turbulence from wall quantities},
	journal = {J. Fluid Mech.},
	volume  = {928},
	pages   = {A27},
	year    = {2021},
	doi     = {10.1017/jfm.2021.812}
}

@article{hetsroni2004,
  author  = {Hetsroni, G. and Tiselj, I. and Bergant, R. and Mosyak, A. and Pogrebnyak, E.},
  title   = {Convection velocity of temperature fluctuations in a turbulent flume},
  journal = {Journal of Heat Transfer},
  volume  = {126},
  number  = {5},
  pages   = {843--848},
  year    = {2004},
  doi = {10.1115/1.1797032}
}

@article{hutchins2011three,
	author  = {Hutchins, N. and Monty, J. P. and Ganapathisubramani, B. and Ng, H. C. H. and Marusic, I.},
	title   = {Three-dimensional conditional structure of a high-{R}eynolds-number turbulent boundary layer},
	journal = {J. Fluid Mech.},
	volume  = {673},
	pages   = {255--285},
	year    = {2011},
	doi     = {10.1017/S0022112010006245}
}

@article{kim1989,
  author  = {Kim, J.},
  title   = {On the structure of pressure fluctuations in simulated turbulent channel flow},
  journal = {Journal of Fluid Mechanics},
  volume  = {205},
  pages   = {421--451},
  year    = {1989},
  doi     = {10.1017/S0022112089002090}
}

@article{kim1993,
  author  = {Kim, J. and Hussain, F.},
  title   = {Propagation velocity of perturbations in turbulent channel flow},
  journal = {Physics of Fluids A},
  volume  = {5},
  number  = {3},
  pages   = {695--706},
  year    = {1993},
  doi = {10.1063/1.858653}
}

@article{kong2000direct,
  author  = {Kong, H. and Choi, H. and Lee, J. S.},
  title   = {Direct numerical simulation of turbulent thermal boundary layers},
  journal = {Physics of Fluids},
  volume  = {12},
  number  = {10},
  pages   = {2555--2568},
  year    = {2000},
  doi = {10.1063/1.1287912}
}

@article{kraichnan1956,
	author  = {Kraichnan, R. H.},
	title   = {Pressure fluctuations in turbulent flow over a flat plate},
	journal = {J. Acoust. Soc. Am.},
	volume  = {28},
	number  = {3},
	pages   = {378--390},
	year    = {1956},
	DOI		= {10.1121/1.1908336}
}

@article{lee2015direct,
  author  = {Lee, M. and Moser, R. D.},
  title   = {Direct numerical simulation of turbulent channel flow up to
             $\mathit{Re}_\tau \approx 5200$},
  journal = {Journal of Fluid Mechanics},
  volume  = {774},
  pages   = {395--415},
  year    = {2015},
  doi = {10.1017/jfm.2015.268}
}

@article{li2008,
	title={A public turbulence database cluster and applications to study Lagrangian evolution of velocity increments in turbulence},
	author={Li, Yi and Perlman, Eric and Wan, Minping and Yang, Yunke and Meneveau, Charles and Burns, Randal and Chen, Shiyi and Szalay, Alexander and Eyink, Gregory},
	journal={Journal of Turbulence},
	volume={9},
	number={N31},
	pages={1--29},
	year={2008},
	publisher={Taylor \& Francis},
	doi={10.1080/14685240802376389}
}

@InBook{          liu2021a,
	author        = "Liu, T. and Sullivan, J.P. and Asai, K. and Klein, C. and
	Egami, Y.",
	title         = "Applications of TSP",
	booktitle     = "Pressure and Temperature Sensitive Paints",
	year          = "2021",
	publisher     = "Springer International Publishing",
	address       = "Cham",
	pages         = "345--398",
	doi           = "10.1007/978-3-030-68056-5_10"
}

@article{lozano2014time,
   author  = {Lozano-Dur{\'a}n, A. and Jim{\'e}nez, J.},
   title   = {Time-resolved evolution of coherent structures in turbulent channels: characterization of eddies and cascades},
   journal = {Journal of Fluid Mechanics},
   volume  = {759},
   pages   = {432--471},
   year    = {2014},
   DOI={10.1017/jfm.2014.575}
 }

@article{marusic2007,
  author  = {Marusic, I. and Heuer, W. D. C.},
  title   = {{R}eynolds number invariance of the structure inclination angle in wall turbulence},
  journal = {Physical Review Letters},
  volume  = {99},
  number  = {11},
  pages   = {114504},
  year    = {2007},
  doi     = {10.1103/PhysRevLett.99.114504}
}

@article{massey2026poisson,
  author  = {Massey, J. and Klewicki, J. and McKeon, B.},
  title   = {On the {P}oisson-source basis of logarithmic wall-pressure-variance growth},
  journal = {Journal of Fluid Mechanics},
  volume  = {1043},
  pages   = {A12},
  year    = {2026},
  doi     = {10.1017/jfm.2026.12040}
}

@article{massey2026spectrum,
  author  = {Massey, J. M. O. and Smits, A. J. and McKeon, B. J.},
  title   = {Two-component inner--outer scaling model for the wall-pressure spectrum at high {R}eynolds number},
  journal = {Journal of Fluid Mechanics},
  volume  = {1034},
  pages   = {A60},
  year    = {2026},
  doi     = {10.1017/jfm.2026.11550}
}

@article{mathis2009,
  author  = {Mathis, R. and Hutchins, N. and Marusic, I.},
  title   = {Large-scale amplitude modulation of the small-scale structures in
             turbulent boundary layers},
  journal = {Journal of Fluid Mechanics},
  volume  = {628},
  pages   = {311--337},
  year    = {2009},
  doi = {10.1017/s0022112009006946}
}

@article{mckeon2010critical,
  author  = {McKeon, B. J. and Sharma, A. S.},
  title   = {A critical-layer framework for turbulent pipe flow},
  journal = {Journal of Fluid Mechanics},
  volume  = {658},
  pages   = {336--382},
  year    = {2010},
  doi     = {10.1017/S002211201000176X}
}

@inproceedings{miozzi2004particle,
	author    = {Miozzi, Massimo},
	title     = {Particle image velocimetry using feature tracking and Delaunay tessellation},
	booktitle = {Proceedings of the 12th International Symposium on Applications of Laser Techniques to Fluid Mechanics},
	venue     = {Lisbon, Portugal},
	location  = {Lisbon, Portugal},
	date      = {2004-07-12/2004-07-15},
	year      = {2004},
	DOI       = {https://doi.org/10.5281/zenodo.23234387}
}

@unpublished{miozzi2026part2,
	author  = {Miozzi, M.},
	title   = {The celerity of footprints as a probe of wall turbulence. {E}lements for a multiscale separation theory},
	year    = {2026},
	note = {to be submitted to Phys. Rev. Fluids}
}

@article{miozzi2026part3,
	author  = {Miozzi, M.},
	title   = {Tracking the multiscale celerity of turbulent wall footprints},
	journal = {arXiv.2611.35204},
	year    = {2026},
	DOI = {10.48550/arXiv.2611.35204},
	note    = {submitted}
}

@article{miozzi2019,
  author  = {Miozzi, M. and Capone, A. and Costantini, M. and Fratto, L. and Klein, C. and Di Felice, F.},
  title   = {Skin friction and coherent structures within a laminar separation bubble},
  journal = {Experiments in Fluids},
  volume  = {60},
  pages   = {13},
  year    = {2019},
  doi = {10.1007/s00348-018-2651-8}
}

@article{miozzi2020,
  author  = {Miozzi, M. and Di Felice, F. and Klein, C. and Costantini, M.},
  title   = {Taylor hypothesis applied to direct measurement of skin friction using data from temperature sensitive paint},
  journal = {Experimental Thermal and Fluid Science},
  volume  = {110},
  pages   = {109913},
  year    = {2020},
  doi = {10.1016/j.expthermflusci.2019.109913}
}

@article{miozzi2024,
  author  = {Miozzi, M. and Schr{\"o}der, A. and Schanz, D. and Willert, C. E. and Klein, C. and Lemarechal, J.},
  title   = {Skin-friction from temperature and velocity data around a wall-mounted cube},
  journal = {Experiments in Fluids},
  volume  = {65},
  pages   = {156},
  year    = {2024},
  doi = {10.1007/s00348-024-03881-2}
}

@article{mosyak2001,
	author  = {Mosyak, A. and Pogrebnyak, E. and Hetsroni, G.},
	title   = {Effect of constant heat flux boundary condition on wall temperature fluctuations},
	journal = {Journal of Heat Transfer},
	volume  = {123},
	number  = {2},
	pages   = {213--218},
	year    = {2001},
	doi     = {10.1115/1.1345886}
}

@article{osterlund2000,
	author  = {\"Osterlund, J. M. and Johansson, A. V. and Nagib, H. M. and Hites, M. H.},
	title   = {A note on the overlap region in turbulent boundary layers},
	journal = {Physics of Fluids},
	volume  = {12},
	number  = {1},
	pages   = {1--4},
	year    = {2000},
	DOI		= {10.1063/1.870250}
}

@article{panton1974,
	author  = {Panton, R. L. and Linebarger, J. H.},
	title   = {Wall pressure spectra calculations for equilibrium boundary layers},
	journal = {J. Fluid Mech.},
	volume  = {65},
	number  = {2},
	pages   = {261--287},
	year    = {1974},
	DOI		= {10.1017/S0022112074001388}
}

@article{renard2015,
  author  = {Renard, N. and Deck, S.},
  title   = {On the scale-dependent turbulent convection velocity in a spatially developing flat plate turbulent boundary layer at {R}eynolds number {$Re_\theta = 13\,000$}},
  journal = {Journal of Fluid Mechanics},
  volume  = {775},
  pages   = {105--148},
  year    = {2015},
  doi = {10.1017/jfm.2015.290}
}

@article{sasaki2019transfer,
	author  = {Sasaki, K. and Vinuesa, R. and Cavalieri, A. V. G. and Schlatter, P. and Henningson, D. S.},
	title   = {Transfer functions for flow predictions in wall-bounded turbulence},
	journal = {J. Fluid Mech.},
	volume  = {864},
	pages   = {708--745},
	year    = {2019},
	doi     = {10.1017/jfm.2019.27}
}

@article{serra2018exact,
  author  = {Serra, M. and V{\'e}tel, J. and Haller, G.},
  title   = {Exact theory of material spike formation in flow separation},
  journal = {Journal of Fluid Mechanics},
  volume  = {845},
  pages   = {51--92},
  year    = {2018},
  doi = {10.1017/jfm.2018.206}
}

@article{stanislas2008,
  author  = {Stanislas, M. and Okamoto, K. and K{\"a}hler, C. J. and Westerweel, J. and Scarano, F.},
  title   = {Main results of the third international {PIV} {C}hallenge},
  journal = {Experiments in Fluids},
  volume  = {45},
  number  = {1},
  pages   = {27--71},
  year    = {2008},
  doi     = {10.1007/s00348-008-0462-z}
}

@article{tiselj2001,
	author  = {Tiselj, I. and Bergant, R. and Mavko, B. and Baj\v{s}i\'{c}, I. and Hetsroni, G.},
	title   = {{DNS} of turbulent heat transfer in channel flow with heat conduction in the solid wall},
	journal = {Journal of Heat Transfer},
	volume  = {123},
	number  = {5},
	pages   = {849--857},
	year    = {2001},
	doi     = {10.1115/1.1389060}
}

@book{townsend1976,
	author    = {Townsend, A. A.},
	title     = {The Structure of Turbulent Shear Flow},
	edition   = {2nd},
	publisher = {Cambridge University Press},
	year      = {1976},
	DOI		  = {10.1017/S0022112056210366}
}

@article{Yang_2022, 
	title={On the wavenumber–frequency spectrum of the wall pressure fluctuations in turbulent channel flow}, 
	volume={937}, 
	DOI={10.1017/jfm.2022.137}, 
	journal={Journal of Fluid Mechanics}, 
	author={Yang, Bowen and Yang, Zixuan}, 
	year={2022}, 
	pages={A39}
	}

@article{zaki2013,
	author  = {Zaki, T. A.},
	title   = {From streaks to spots and on to turbulence: exploring the dynamics of boundary layer transition},
	journal = {Flow Turbul. Combust.},
	volume  = {91},
	number  = {3},
	pages   = {451--473},
	year    = {2013},
	DOI		= {10.1007/s10494-013-9502-8}
}

@article{zhang2016qsqh,
  author  = {Zhang, Chi and Chernyshenko, Sergei I.},
  title   = {Quasisteady quasihomogeneous hypothesis and exact quasi-steady large-scale--small-scale interaction},
  journal = {Physical Review Fluids},
  volume  = {1},
  pages   = {014401},
  year    = {2016},
  doi     = {10.1103/PhysRevFluids.1.014401}
}

\end{document}